\documentclass[prd,aps,twocolumn,letterpaper,floatfix,superscriptaddress]{revtex4-2}

\usepackage{graphicx,psfrag,mathrsfs}
\usepackage{amsmath,amsfonts,amssymb,amsthm}
\normalsize
\usepackage{booktabs}
\usepackage[colorlinks,allcolors=blue!60!black]{hyperref}
\usepackage{url}
\usepackage{xcolor}
\usepackage{orcidlink}

\newcommand{\bam}{\texttt{BAMcore}}
\newcommand{\BAM}{\texttt{BAM}}
\newcommand{\bamps}{\texttt{bamps}}

\graphicspath{{figures/}}

\def\p{\partial}

\def\Madm{M_{\rm ADM}}
\def\tff{t_{\rm ff}}
\def\rPsi{r\Psi_4}
\def\lie{\mathcal{L}}

\begin{document}

\title{
  100 Black Holes in Numerical Relativity on GPUs with BAMcore
}

\newcommand{\AffJena}{
  Theoretisch-Physikalisches Institut, Friedrich-Schiller-Universit\"at Jena,
  07743 Jena, Germany
}
\newcommand{\AffCambridge}{
  Department of Applied Mathematics and
  Theoretical Physics, Centre for Mathematical Sciences, University of
  Cambridge, Wilberforce Road, Cambridge CB3 0WA, United Kingdom
}
\newcommand{\AffPotsdam}{
  Institut für Physik und Astronomie, Universit\"at Potsdam,
  Haus 28, Karl-Liebknecht-Str. 24/25, 14476 Potsdam, Germany
}
\newcommand{\AffPotsdamAEI}{
  Max Planck Institute for Gravitational Physics (Albert Einstein Institute),
  Am M\"uhlenberg 1, 14476 Potsdam, Germany
}
\newcommand{\AffLisbon}{
  Centro de Astrof\'{\i}sica e Gravita\c c\~ao -- CENTRA, Departamento
  de F\'{\i}sica, Instituto Superior T\'ecnico -- IST, Universidade de
  Lisboa -- UL, Av.\ Rovisco Pais 1, 1049-001 Lisboa, Portugal
}
\newcommand{\AffPatras}{
Laboratory of Universe Sciences, Department of Physics, University of Patras, 26500 Greece
}

\author{Bernd Br\"ugmann\orcidlink{0000-0003-4623-0525}}
\affiliation{\AffJena}

\author{Henrique Gieg\orcidlink{0000-0002-1830-2694}}
\affiliation{\AffPotsdam}

\author{Felix M. Heinze\orcidlink{0009-0005-2715-1751}}
\affiliation{\AffJena}

\author{Guilherme Leite Bruz\~ao\orcidlink{0009-0004-0301-0295}}
\affiliation{\AffJena}

\author{Ivan Markin\orcidlink{0000-0001-5731-1633}}
\affiliation{\AffPotsdam}

\author{Ananya Adhikari\orcidlink{0000-0002-3890-3577}}
\affiliation{\AffLisbon}

\author{Leon Berthel\orcidlink{0009-0002-5593-7733}}
\affiliation{\AffJena}

\author{Daniela Cors\orcidlink{0000-0002-0520-2600}}
\affiliation{\AffCambridge}

\author{Conner Dailey\orcidlink{0000-0003-2488-3461}}
\affiliation{\AffJena}

\author{Tim Dietrich\orcidlink{0000-0003-2374-307X}}
\affiliation{\AffPotsdam}
\affiliation{\AffPotsdamAEI}

\author{Jorge Exp\'osito-Pati\~no\orcidlink{0009-0007-5136-3126}}
\affiliation{\AffLisbon}

\author{David Hilditch\orcidlink{0000-0001-9960-5293}}
\affiliation{\AffLisbon}

\author{Krinio Marouda\orcidlink{0000-0003-1030-8853}}
\affiliation{\AffPatras}

\author{Anna Neuweiler\orcidlink{0000-0003-3205-8373}}
\affiliation{\AffPotsdam}

\author{Hannes R. R\"uter\orcidlink{0000-0002-3442-5360}}
\affiliation{\AffLisbon}

\author{Mads Sørensen\orcidlink{0009-0008-0151-1407}}
\affiliation{\AffJena}

\date{19 December 2026}

\begin{abstract}
  Numerical relativity simulations address computational challenges of
  increasing complexity. We present \bam, a new code that implements
  the methods of the codes \BAM\ and \bamps\ for GPU computing with
  Kokkos and MPI. As a first step, fourth-order finite differencing
  methods with adaptive mesh refinement have been implemented for
  vacuum spacetimes.
  Features include refinements on cell-centered grids in a global
  octree, a fourth-order multigrid elliptic solver on the same grids,
  and local time-stepping with dense Runge-Kutta methods at refinement
  boundaries. The puncture method for black hole initial data,
  evolutions, black hole parameter estimates, and gravitational wave
  extraction is available.
  As examples we show critical collapse of Brill waves in
  3d, and first exploratory simulations of $N > 2$ black holes up to
  $N=100$.
  We consider compact black hole clusters with randomized initial
  positions and momenta that collapse toward a central black hole in
  about twice the free-fall time. Such clusters benefit from spatial
  and temporal local refinements, ranging from high resolution near
  each black hole puncture to large grids in the wave zone.
  Such dynamic grids pose a non-trivial challenge
  for distributed GPU computing. We demonstrate robust performance of
  \bam\ for up to $N=100$ black holes on small GPU clusters.
\end{abstract}

\maketitle

\section{Introduction}\label{sec:intro}

Einstein's general relativity (GR) is currently our best theory of
gravity and is capable of describing strong-field regimes reliably.
However, exact solutions of the Einstein equations are known only for
spacetimes with a high degree of symmetry, and perturbative methods
break down once the gravitational field becomes strong and highly
dynamical. For such spacetimes we have to rely on numerical solutions,
and obtaining them is the central goal of numerical relativity.

Over the last decades, the field has advanced considerably and has
become a key part of computational astrophysics. Prominent examples are
simulations of compact binaries required to build
gravitational-waveform models and to interpret gravitational-wave
signals, starting with the binary black hole (BBH) merger GW150914
observed by the LIGO detectors~\cite{LIGOScientific:2016aoc} and
continuing with the many detections that
followed~\cite{LIGOScientific:2018mvr,LIGOScientific:2020ibl,
  LIGOScientific:2021usb,KAGRA:2021vkt,LIGOScientific:2025slb,
  LIGOScientific:2026wfs},
including binary neutron star~\cite{LIGOScientific:2017vwq,LIGOScientific:2020aai} and black hole--neutron star systems \cite{LIGOScientific:2021qlt,LIGOScientific:2024elc}.
Numerical relativity for gravitational wave astronomy is a major topic,
e.g.~\cite{AfsAkcAma23,Bru18,Hil24}, but it has also revealed new
phenomena within GR itself, such as critical behavior at the threshold
of black hole formation~\cite{Cho92,GunMar07}, and is increasingly
applied in cosmology~\cite{AurCloLim24}.

Across numerical relativity applications, the computational demands
keep growing. Waveform modeling requires more orbits, higher accuracy,
and large sets of runs covering the parameter space of the sources.
Simulations with matter often add microphysics, magnetic fields, and
neutrino transport. Systems with more than two compact objects must
resolve a wide range of length scales over long times, and studies of
critical collapse require many evolutions at very high resolution to
locate the threshold of black hole formation. Meeting these demands
requires better numerical methods,
but also relies on an efficient use of the available hardware.
Much of the capacity of current supercomputers lies in graphics
processing units (GPUs)~\cite{MilAdaBal25},
and codes that were designed for clusters of
CPUs do not carry over without significant changes~\cite{AleAlmBel20}.

Over the last years, numerous groups have reacted to this change in
hardware with new codes or backends for GPUs.  Early uses of GPUs in
numerical relativity include general relativistic magnetohydrodynamics
in a given spacetime~\cite{Zin11}, the evolution of a single black
hole~\cite{Bru11}, and a port of the spectral code SpEC for single
black holes~\cite{LewPfe18}.
The current codes for dynamical spacetimes on GPUs fall into three
groups by the way they address the hardware. Some are based directly
on CUDA~\cite{NicBucGar08}, among them the GPU version of
Dendro-GR~\cite{FerNeiHir19,FerNeiHir22,FerNeiZlo23} and an elliptic
solver generated with NRPy~\cite{TooWerAss25}.
Others are built on
Kokkos~\cite{EdwTroSun14,TroLebArn22}, a C++ library for performance
portability that maps parallel loops and data to
various backends, including CUDA.
Examples are AthenaK~\cite{StoMulFie24,ZhuFieZap24,FieZhuRad24},
with physics from
GR-Athena++~\cite{DasZapCoo21}, and three further codes presented in
2026 alone, SACRA-K~\cite{HanKiuShi26}, GRACE~\cite{MusEckTop26}, and
ANRe-M1~\cite{KurShi26}. A third group is built on
AMReX~\cite{ZhaAlmBec19}, a framework for block-structured mesh
refinement that provides the grids, their refinement and the
communication together with the support for GPUs. To this group belong
the GPU extensions of the Einstein
Toolkit~\cite{ShaMoeBra22,KalAlt24,JiHaaZlo25} on the driver CarpetX,
GRTeclyn~\cite{GRTeclyn_web}, the successor of
GRChombo~\cite{CloFigFin15,AndAreAur21}, and MHDuet~\cite{PalAlt25}.
For \bam, we decided to use Kokkos as a reasonably light-weight
interface to GPU hardware.

Many codes (including ours) were originally written for CPUs, using
MPI+X for parallel high-performance computing.
\BAM\ \cite{Bru96,BruGonHan06,ThiBerBru11,DieBerUje15,NeuDieBru24} is
a finite difference (FD) code
with an adaptive mesh refinement (AMR) scheme based on a hierarchy of
nested boxes, with the inner boxes following the compact objects.
\bamps\ \cite{HilWeyBru15,RenCorHil23} started as a spin-off for
spectral element (SE) methods and is used mainly for critical collapse
and boson stars. Its first version~\cite{Bru11} was used for the early
black hole evolution on GPUs mentioned above, implementing a
CUDA target for the Mathematica code generator shared by \BAM\ and
\bamps.

In this work we consider a key building block for more general
simulations: numerical relativity for strong fields in vacuum, namely
spacetimes with two or more black holes and the critical collapse of
gravitational waves.

The $N$-black-hole problem for $N\geq 2$ profits directly from GPU
computing. Here we consider the puncture method for black
holes~\cite{BraBru97,Bru97}, which is applicable to $N$ black
holes. Although the main focus of early
simulations~\cite{CamLouMar05,BakCenCho05,Pre05,BruTicJan03} was on
obtaining stable orbits for $N=2$, the gauge condition of the
``moving puncture'' method \cite{CamLouMar05,BakCenCho05} applies
directly also to $N=3$, as first demonstrated
in \cite{LouZlo07a}.
Nevertheless, there are not many fully relativistic studies of more
than two black holes.  The few existing ones considered for example
general configurations of several black
holes~\cite{LouZlo07a,GalBruCao10,PonLouZlo10,QiaLiu26}, the dynamics
and gravitational-wave emission of three-black-hole
systems~\cite{CamLouZlo07f,ImbMerSer21,FicCiaLou23,FicLou24,
  CarFicRed26}, and the encounters of a binary with a single black
hole or with a second binary~\cite{HeiBruDie25}, computed with
\BAM. For $N\geq 10$, there are simulations of a cluster of 25 black
holes~\cite{BamShaRui25} and 13 black holes modeling a fragmented
accretion disk~\cite{WuMosVu26}. Part of the reason for the scarcity
of these studies is cost.
Every black hole requires sufficient numerical resolution locally, the
interesting time scales are long, and since the dynamics are chaotic,
with small changes in the initial data leading to very different
outcomes, a few runs do not suffice, e.g.~to investigate the
statistical properties of the outcomes reliably.

A second problem, which asks for resolution rather than for long run
times, is the collapse of gravitational waves. For a new code it is
first of all a strong-field test: the runs are short, the fields are
smooth but highly nonlinear, and there are robust results to compare
with.
Brill waves~\cite{Bri59} are axisymmetric vacuum data that can be
formulated as a one-parameter initial data family parametrized by its
amplitude.
Weak waves disperse, strong waves collapse to a black hole, and near
the threshold the solution develops structure on ever smaller
scales~\cite{AbrEva93}.  For the family that we consider the threshold
is known accurately from axisymmetric
simulations~\cite{HilWeyBru17,SuaRenCor22,LedKhi21,BauBruCor23}, see
Sec.~\ref{sec:brill}.
A code that handles the threshold in three dimensions opens the way
from critical collapse in axisymmetry to critical collapse without
symmetries. This is of current interest, see for example
also~\cite{Pre26,KehUng24}.

In this paper we present \bam, a new code for numerical relativity on
GPUs. It is a new implementation based on Kokkos and MPI, designed as a
backend for the \BAM/\bamps\ family of codes. \bam\ takes its methods
for black holes from \BAM: the moving puncture method, fourth-order
finite differences, and refinement by boxes that follow the black holes.
New is the organization of the grids and of the data, which is
closer to the list of grids that we introduced in \bamps\ for adaptive
mesh refinement (AMR)~\cite{RenCorHil23}. All grids are cubes of the
same size in an octree, the exchange of data between refinement levels
is arranged so that all levels are handled in one pass, each level takes
its own time step, with buffer points filled from the dense output of
its parent, and puncture initial data are computed by a multigrid method
on the same grids and GPUs. \bam\ relies on the Mathematica code
generator of \BAM\ and \bamps, which now writes kernels for Kokkos. We
describe these choices and the reasons for them, collect the
discretization formulas in one place, and then present first
applications.

For vacuum critical collapse, we evolve Brill waves in three dimensions
without symmetry assumptions and tune the amplitude toward the threshold
of collapse. To our knowledge, this is the first study of the threshold
in three dimensions at this level of detail. The threshold we find
agrees with the axisymmetric results to four parts in $10^4$ and
approaches them with increasing resolution.
For black holes, we show the calibration binary of \cite{BruGonHan06},
four of the encounters of \cite{HeiBruDie25} up to time $2200\,M$,
among them a double merger of three black holes, and, as a
demonstration, clusters of 10 to 100 black holes that collapse to a
single horizon.
We report the cost of these runs and what limits the performance on
several servers.

In this work, we focus on the implementation of finite difference methods.
\bam\ also implements the spectral
element method of \bamps\ on the same octree. Applications of it, and of
the two methods combined, are ongoing work and will be reported
elsewhere. The mid-term goal of \bam\ is to enable FD, SE, and hybrid
SE+FD methods for numerical relativity on clusters with many GPUs and
many servers.

The paper is organized as follows. Section~\ref{sec:code} summarizes the
methods and the design of the code, and Sec.~\ref{sec:disc}  collects the
discretization formulas. Basic tests are summarized in
Sec.~\ref{sec:tests}. The collapse
of Brill waves, with the shortest runs, is the subject of
Sec.~\ref{sec:brill}. Sections~\ref{sec:two}, \ref{sec:three},
and~\ref{sec:many} present the results for two black holes, for three
and four black holes, and for ten or more black holes, respectively.
The cost of the runs and the performance on several GPUs are discussed
in Sec.~\ref{sec:perf}, and we conclude in Sec.~\ref{sec:conclusions}.
We use geometric units, $G = c = 1$. Masses, lengths, and times are
given in units of $M$, which is the total mass for the binary of
Sec.~\ref{sec:two} and the mass of two black holes in
Sec.~\ref{sec:three}, as in~\cite{HeiBruDie25}.
In Sec.~\ref{sec:many} we use the bare mass of the punctures,
the ADM mass of a cluster, and its free-fall time, see there.

\section{The code in brief}\label{sec:code}

For black holes \bam\ implements the moving puncture method with
fourth-order finite differences as in \BAM~\cite{BruGonHan06}, which
also allows Brill wave evolutions.
New features are the computational kernels for Kokkos, as well as the
organization of the grids and of the data, which is designed with GPUs
in mind.
This section summarizes the main choices for the equations and the
numerical methods. The implementation with Kokkos and MPI is the
subject of Sec.~\ref{sec:impl}, and the discretization formulas follow
in Sec.~\ref{sec:disc}.

\subsection{Equations, gauges, initial data, diagnostics}
\label{sec:equations}

We evolve the BSSN equations in the moving puncture method with the
choices of~\cite{BruGonHan06}. The evolved variables are the
conformal factor $\chi = \psi^{-4}$~\cite{CamLouMar05}, the conformal
metric $\tilde\gamma_{ij} = \chi \gamma_{ij}$, the trace $K$ of the
extrinsic curvature, its conformally rescaled trace-free part $\tilde
A_{ij}$, and the conformal connection functions $\tilde\Gamma^i =
-\p_j \tilde\gamma^{ij}$. The evolution equations are
\begin{align}
  (\p_t - \lie_\beta)\, \chi ={}& \frac{2}{3}\, \chi\,
     (\alpha K - \p_j \beta^j) , \label{eq:chi} \\
  (\p_t - \lie_\beta)\, \tilde\gamma_{ij} ={}& -2 \alpha \tilde A_{ij} ,
     \label{eq:gamma} \\
  (\p_t - \lie_\beta)\, K ={}& - D^i D_i \alpha
     + \alpha \big(\tilde A_{ij} \tilde A^{ij} + \tfrac{1}{3} K^2\big) ,
     \label{eq:K} \\
  (\p_t - \lie_\beta)\, \tilde A_{ij} ={}& \chi\,
     \big[- D_i D_j \alpha + \alpha R_{ij}\big]^{\rm TF} \nonumber \\
     & + \alpha \big(K \tilde A_{ij}
        - 2 \tilde A_{ik} \tilde A^k{}_j\big) , \label{eq:A} \\
  \p_t \tilde\Gamma^i ={}& \tilde\gamma^{jk} \p_j \p_k \beta^i
     + \frac{1}{3}\, \tilde\gamma^{ij} \p_j \p_k \beta^k
     + \beta^j \p_j \tilde\Gamma^i \nonumber \\
     & - \tilde\Gamma^j \p_j \beta^i
     + \frac{2}{3}\, \tilde\Gamma^i \p_j \beta^j \nonumber \\
     & - 2 \tilde A^{ij} \p_j \alpha
     + 2 \alpha\, \tilde\Gamma^i{}_{jk} \tilde A^{jk} \nonumber \\
     & - 3 \alpha \tilde A^{ij} \p_j \ln \chi
     - \frac{4}{3}\, \alpha \tilde\gamma^{ij} \p_j K .
     \label{eq:Gamma}
\end{align}
Here $D_i$ is the covariant derivative of the physical metric
$\gamma_{ij}$, TF denotes the trace-free part with respect to
$\gamma_{ij}$, and indices of $\tilde A_{ij}$ are raised with
$\tilde\gamma^{ij}$. In Eqs.~(\ref{eq:chi}) and~(\ref{eq:K}),
$\lie_\beta$ acts as $\beta^k \p_k$, and on the two tensors of weight
$-2/3$ as
\begin{equation}
  \lie_\beta \tilde\gamma_{ij} = \beta^k \p_k \tilde\gamma_{ij}
  + \tilde\gamma_{ik} \p_j \beta^k + \tilde\gamma_{jk} \p_i \beta^k
  - \frac{2}{3}\, \tilde\gamma_{ij} \p_k \beta^k ,
  \label{eq:lie}
\end{equation}
and likewise for $\tilde A_{ij}$. The Ricci tensor is computed as
$R_{ij} = \tilde R_{ij} + R^\chi_{ij}$. With $\phi = -\frac{1}{4} \ln
\chi$ and the covariant derivative $\tilde D_i$ of
$\tilde\gamma_{ij}$,
\begin{align}
  \tilde R_{ij} ={}& - \frac{1}{2}\, \tilde\gamma^{lm} \p_l \p_m
     \tilde\gamma_{ij} + \tilde\gamma_{k(i} \p_{j)} \tilde\Gamma^k
     + \tilde\Gamma^k \tilde\Gamma_{(ij)k} \nonumber \\
     & + \tilde\gamma^{lm} \big( 2 \tilde\Gamma^k{}_{l(i}
       \tilde\Gamma_{j)km} + \tilde\Gamma^k{}_{im} \tilde\Gamma_{klj}
       \big) , \label{eq:Rtilde} \\
  R^\chi_{ij} ={}& - 2 \tilde D_i \tilde D_j \phi
     - 2 \tilde\gamma_{ij} \tilde D^k \tilde D_k \phi \nonumber \\
     & + 4 \tilde D_i \phi \tilde D_j \phi
     - 4 \tilde\gamma_{ij} \tilde D^k \phi \tilde D_k \phi .
     \label{eq:Rchi}
\end{align}
The algebraic constraints $\det \tilde\gamma_{ij} = 1$ and
$\tilde\gamma^{ij} \tilde A_{ij} = 0$ and the use of the evolved
$\tilde\Gamma^i$ are treated as in~\cite{BruGonHan06}.

For black holes the gauge is 1+log slicing and the gamma driver
shift~\cite{AlcBruDie02}, with advection terms in all three equations,
\begin{align}
  (\p_t - \beta^j \p_j)\, \alpha ={}& -2 \alpha K , \label{eq:lapse} \\
  (\p_t - \beta^j \p_j)\, \beta^i ={}& \frac{3}{4}\, B^i ,
     \label{eq:shift} \\
  (\p_t - \beta^j \p_j)\, B^i ={}& (\p_t - \beta^j \p_j)\,
     \tilde\Gamma^i - \eta B^i . \label{eq:B}
\end{align}
The damping parameter $\eta$ is a constant or a function of
position~\cite{MueBru09}, see Sec.~\ref{sec:clusetup}. Initial data
are puncture data~\cite{BriLin63,BowYor80,BraBru97} for any number of
black holes with momenta and spins. At the outer boundary we impose a
radiative condition on all variables, see~Sec.~\ref{sec:disc}.  We
have not changed the puncture method itself, but the improved moving
puncture techniques of~\cite{EtiBakPas14,Eti24} are of
interest for \bam\ as well and will be examined in the future.

Gravitational waves are extracted as modes of the Newman-Penrose
scalar $\Psi_4$ on coordinate spheres.
The punctures are tracked by integrating the shift at their positions,
$\dot x^i_{\rm p} = -\beta^i(x_{\rm p})$~\cite{CamLouMar05}, with the
second-order method of \BAM~\cite{BruGonHan06}, see
Sec.~\ref{sec:disc}.
In addition, each puncture
carries a set of small coordinate spheres that move with it, on which
we compute the mean expansion, and mass and spin of the black hole.
These ``puncture spheres'' replace a horizon finder in the runs shown
here. We implement a general-purpose pointwise sixth-order Lagrange
interpolator for the spheres of $\Psi_4$ and for the puncture
parameters. These are local operations that can be costly for a
distributed GPU code, but profiling indicates that the current
implementation in Kokkos is sufficiently efficient.

For the collapse of gravitational waves we add three elements. The
initial data are imported from the pseudospectral elliptic solver
\texttt{elliptic\_math}, which was recently developed as part of the
\bamps\ project~\cite{AdhLeiMen26}.
The gauge is the one used with \bamps\ for this
problem~\cite{HilWeyBru17}, carried over to BSSN as
in~\cite{HilWeyBru15}: harmonic slicing with a source term of
strength $c$ and a damped harmonic shift with damping parameter
$\eta_S$,
\begin{align}
  (\p_t - \beta^j \p_j)\, \alpha ={}& - \alpha^2 K
  + c\, \ln \frac{\sqrt{\gamma}}{\alpha} ,
  \label{eq:harmonic} \\
  (\p_t - \beta^j \p_j)\, \beta^i ={}& \alpha^2 \chi \Big[
  \tilde\Gamma^i + \frac{1}{2}\, \tilde\gamma^{ij} \p_j \ln \chi
  \nonumber \\
  & \qquad - \tilde\gamma^{ij} \p_j \ln \alpha \Big]
  - \eta_S \beta^i ,
  \label{eq:hshift}
\end{align}
where $\gamma = \chi^{-3}$ is the determinant of the physical metric.
We use $c = 0.4$ and $\eta_S = 6$, which are the parameters $\eta_L =
0.4\, \alpha^{-2}$, $p = 1$, $\eta_S = 6$
of~\cite{HilWeyBru17,SuaRenCor22}.
Finally we compute the Kretschmann
scalar $I = R_{abcd} R^{abcd}$ on the GPU at every analysis step. Its
largest value on the grid at a given time is our main diagnostic for
the strength of the field. $I$ is a scalar, but a comparison of its
values between two computations requires an identification of the
points of spacetime. At the same coordinate position and coordinate
time, or as the maximum over a slice, a different gauge in general
samples a different point of spacetime, so the size of $I$ has to be
interpreted with care. See for
example~\cite{BauBruCor23,AdhLedCor26}, where the comparison between
codes is made through the maximum of $I$ over the entire evolution of
a subcritical run or in coordinates constructed for this purpose.

\subsection{An octree of identical grids}

The domain is a cube covered by refinement levels with grid spacings
$h_l = h_0/2^l$, where $l$ is the level's index.
In \BAM\ a level consists of a few boxes whose size
is adapted to the black holes. In \bam\ every grid on every level is a
cube with the same number of points, $n^3$ with $n = 16$ to $32$, and
a level is a collection of such grids. A larger refined region means
more grids, not larger ones. The grids form an octree: a refined grid
has eight children that cover its octants, and grids that touch across
a face, an edge or a corner differ by at most one
level, see for example also~\cite{BurWilGha11}.
This is the first design choice for GPUs.
One kernel handles any grid, memory comes in equal pieces, and the
grid is the unit of work that is distributed among the GPUs. The size
$n$ is a trade-off. Small grids follow the black holes closely, while
large grids have less overhead from the buffer points that surround
each grid (Sec.~\ref{sec:refbnd}). With four layers of buffer points
a grid stores $(n+8)^3$ points, which is $3.4$, $2.4$, and $2.0$
times $n^3$ for $n = 16$, $24$, and $32$. Different from most octree
codes, a refined grid stays in the evolution. Each level covers its
entire region, so that the levels overlap as the nested boxes of
\BAM\ do, which we use at refinement boundaries, for time steps per
level, and in the multigrid solver.

\subsection{Finite differences and refinement boundaries}
\label{sec:refbnd}

Derivatives are approximated by fourth-order finite differences with
lopsided stencils for the advection terms and Kreiss-Oliger
dissipation, as in~\cite{BruGonHan06}. The grids are cell-centered.
Each grid is enlarged by four layers of buffer points on every side.
Where a grid has a neighbor on its own level, the buffer points are
copies of the neighbor's points.

The treatment of refinement boundaries is a key technical decision. It
determines the accuracy and stability at the boundaries, and on GPUs
it can dominate the cost, since it is the part of the algorithm that
is irregular, couples the levels, and requires most of the
communication. Our choices are as follows. Data are exchanged between
levels in both directions by sixth-order Lagrangian interpolation, and
only for a subset of points: the buffer points of fine grids at a
refinement boundary are interpolated from the parent grid, and coarse
points that are covered by a finer level are replaced by values
interpolated from the fine grids. Since points of different levels
never coincide on cell-centered grids, interpolations occur on both sides.
As a special feature, we choose a data layout such
that the buffer points of a fine grid can be computed from its parent
alone. The four buffer layers of the parent suffice to fill the three
layers that the stencils of the child read, so that no neighbors of
the parent are involved.

The order of these operations matters. In the simplest scheme the
levels are processed one after the other, first restricting from fine
to coarse and then filling fine buffers from coarse to fine, which
makes each level wait for the next. We instead fill the fine buffer
points of all levels at once from the coarse data when they become
available, and replace the covered coarse points once per time
step. The levels then do not depend on each other within a Runge-Kutta
stage, and all grids can be handled in one pass and with two exchanges
of data between GPUs instead of one chain of exchanges through the
levels. Near a refinement boundary the fine buffer points see coarse
data that were evolved at the coarse resolution for at most one time
step, which is what Berger-Oliger schemes~\cite{BerOli84} do as well.

Two further choices concern runs on several GPUs. If the parent of a
grid resides on another GPU, a copy of the parent is kept, a ``ghost
parent'', and received as one whole grid including its buffer points.
For neighbors on the same level only the layers of buffer points that
are read are exchanged (``shells''), not whole grids.

\subsection{Time stepping}

Time integration is performed by the method of lines with the classical
fourth-order Runge-Kutta scheme (RK4). All levels can take the same time
step, which is simple and was used for the first tests. For production runs
each level takes its own time step, $\Delta t_l \propto h_l$, in the
order of Berger and Oliger~\cite{BerOli84}. The buffer points of a
fine level at intermediate times are then obtained from the dense
output of the Runge-Kutta step of its parent~\cite{Mon15}, an
approach that was recently also implemented for GPUs in the Einstein
Toolkit~\cite{JiHaaZlo25}. This
raises the order of the interpolating polynomial in time from two in \BAM,
which interpolates between three time levels of the coarse grid, to
three.
The order could be raised further, but as in \BAM\ the error of the
time stepping is not the leading error in our applications, and the
third order at the refinement boundaries has not shown up in our
tests.  Dense output suits GPUs. It needs no data of earlier time
steps and no additional exchange between GPUs, since everything that a
fine grid requires during a coarse step is contained in the stages of
its parent. It does require all intermediate stages of the step, so we
use the standard form of RK4 and store the stages, where \BAM\ uses a
simple low-storage form of RK4 that accumulates the result without
keeping the stages. The outermost levels share one time step, which
corresponds to the time step that is held fixed on the outer levels in
\BAM. For binaries this is faster by a factor of about $2.5$ than a
single time step (Sec.~\ref{sec:r1bo}).

\subsection{Moving boxes and regridding}

The refined region is defined as in \BAM, for now without cubed
spheres for the far zone. On the outer levels it is a cube about the
origin that does not change. On the inner levels there is one box
about each puncture, which follows the puncture. In \bam\ a box is a
set of grids of the octree, so that boxes move in steps of whole
grids, and boxes that overlap are simply the union of their grids.
When the punctures have moved far enough,
the tree is rebuilt: new grids are filled by interpolation from their
parents, grids that remain keep their data, and the grids can be
redistributed among the GPUs. The number of levels can differ between
punctures, which matters once black holes of different mass are
present after mergers. We have also implemented a method that removes
punctures from the refinement when they are about to leave the region
of the fine levels.

At the current level of accuracy the regridding leaves no trace in
the constraints. This statement refers to puncture evolutions with
refinement that is tied ad hoc to the punctures. Refinement
indicators as in \bamps~\cite{RenCorHil23} remain to be explored.

Profiling shows that regridding costs a roughly constant fraction of
the run time, set by the number of grids per GPU (20 to 30 percent on
NVIDIA H200), while the cost of the analysis grows with the number of black
holes. For both there are immediate and inexpensive improvements, so
we do not expect them to limit runs with a few hundred black holes on
a few dozen nodes.

\subsection{Elliptic solver}\label{sec:mg}

Puncture data require the solution of one nonlinear elliptic equation,
the Hamiltonian constraint for the regular part $u$ of the conformal
factor~\cite{BraBru97}. Many evolution codes rely on external solvers
for their initial data, as we do for neutron stars. An elliptic
solver on GPUs based on hyperbolic relaxation was presented
in~\cite{TooWerAss25}. For punctures, \bam\ has its own solver, a
multigrid method that works on the grids
of the evolution and on the GPUs.

The grid layout of \bam\ is naturally compatible with multigrid. The
levels of the octree overlap, each level covers its entire region, and
the levels differ by a factor of two in resolution, so that they can
serve directly as the levels of a multigrid cycle. Below level $l=0$ the
hierarchy is continued by a few coarser uniform grids. The
nonlinearity is handled intrinsically by the full approximation scheme
(FAS), as in the multigrid solvers of our earlier
codes~\cite{BraBru97,Bru97,BruGonHan06}, with a pointwise
Jacobi-Newton iteration as smoother and V cycles.

The multigrid of \BAM\ is second-order accurate. Here the equation is
discretized with the fourth-order stencils of the evolution. Since $u$
is only $C^2$ at the punctures, it is not obvious how well a
higher-order scheme should work, but \cite{GalBruCao10} has shown
that higher-order finite differences are effective for puncture data
away from the punctures. The solver works remarkably well. On nested
cubes the residual falls by a factor of about $0.3$ to $0.4$ per
cycle, independent of the resolution and of the number of levels, and
about 20 cycles reduce it to $10^{-11}$.
On the general layouts with one box per puncture the rate is lower,
but in all cases so far not worse than a factor of about $0.7$ and 50
cycles.
This is more accurate and efficient than the second-order multigrid of
\BAM\ used in~\cite{HeiBruDie25}. The solve may take seconds, compared
to hours for the evolution. For two punctures on five levels with 20
million points, 23 cycles take $4.6$\,s on one NVIDIA H100 GPU. This
holds on several GPUs and for any number of punctures: all initial
data shown below, from two to one hundred black holes, were obtained
in this way.

\subsection{Implementation: Kokkos, MPI and verification}
\label{sec:impl}

\bam\ makes a conservative transition from C to C++. The backend is
written in C++, as Kokkos requires, while code structures that do not
need it remain in C for now (with small adjustments). The entire code
is compiled according to the C++20 standard. Parallelization is by
Kokkos and MPI, so far with the OpenMP and CUDA backends of
Kokkos. The code runs on CPUs as well, but the main targets are runs on
many GPUs across several nodes.
The kernels for the evolution equations are written by the
Mathematica code generator of \BAM\ and \bamps, which now produces
C++ for Kokkos. In parts of the algorithm this ensures numerical
identity with the earlier codes, for example for the puncture method
of \BAM.

All grid functions of all grids of a process are stored in a single
five-dimensional array on the GPU, indexed by grid, variable, and the
three directions. A computational kernel, for example the right-hand
side of the evolution equations, is one parallel loop over all points
of all grids of a range of levels, so that the GPU idle time is reduced
even when the grids are small.
Each MPI process drives one GPU, and data are
sent between GPUs directly from device memory with a CUDA-aware MPI.
The tree is small and is kept in full on every process. Which data
have to be sent where is therefore known to each process without
communication, and changes of the tree are computed identically
everywhere. The grids are distributed level by level by recursive
coordinate bisection.

In many settings we can rely on bitwise reproducibility: a run gives
identical results, bit by bit, for different numbers of processes and
different distributions of the grids, after a restart from a
checkpoint, and even across different GPU architectures. This is very
helpful in the development of the parallel algorithms, since a
difference in the last digit signals an error. In the special
situations where bitwise agreement is not available, we can still rely
on agreement at the level of round-off.

Most numerical results were obtained with Kokkos 5.2.1,
released in August 2026.
We encountered two specific technical issues. One is related to
five-dimensional Kokkos views and 64-bit integer indexing. The array
of one GPU exceeds $2^{31}$ values already in moderate runs, and since
the position of an element is computed in the integer type of its
subscripts, all kernels have to use 64-bit subscripts.
The other is related to the behavior of CUDA-aware MPI based on
UCX~\cite{ShaVenLop15}. Device memory that has been passed to MPI
remains registered after it is freed, which exhausted the memory of
the GPUs after several regrids until we allocated the field data and
the communication buffers only once.

At the time of writing, Kokkos~\cite{EdwTroSun14,TroLebArn22} is
an established software layer for high-performance computing
on GPUs. Let us comment briefly on alternatives that we considered,
some of which have features that may be more suitable for other
simulation targets. For \bamps\ we first implemented and experimented
with a direct interface to CUDA kernels~\cite{Bru11}, and CUDA remains
a viable choice in general. Kokkos can still be considered
light-weight, at least in the way \bam\ uses it, while it offers a
higher-level and less hardware-dependent interface to GPUs than
CUDA. We also experimented with device offloading in OpenMP for \BAM,
in the context of AMD GPUs, and recall that early on there were
already alternatives to Kokkos such as RAJA~\cite{BecBurHor19}. To go
one step further, libraries for adaptive mesh refinement in three
dimensions with GPU support exist, with AMReX~\cite{ZhaAlmBec19} a
prime example in numerical relativity~\cite{ShaMoeBra22,KalAlt24,JiHaaZlo25}.
In fact, AMReX is a near perfect fit for \BAM's infrastructure (large-box AMR)
and a current porting of \BAM\ including also the
hydrodynamical routines is ongoing~\cite{Gieg_inprep}.
The early development of \bamps\ decided on a standalone code tailored
to specific problems of numerical relativity, after evaluating
libraries such as p4est~\cite{BurWilGha11} and
deal.II~\cite{ArnBanBla26} as alternatives at the time. The choice of
Kokkos 5 and C++20 for \bam\ is motivated by the idea to provide a
unified, light-weight backend for FD, SE, and hybrid SE+FD methods,
that is, a software layer in which we have easy access to and full
control over the implementation details for a specific set of
numerical algorithms.
We assume that the development of Kokkos for high-performance
computing will continue, similar to the long-term success of MPI.

\section{Discretizations}\label{sec:disc}

For completeness, we collect the explicit formulas for the
discretization in \bam\ in this section. For fourth-order convergence
(and the relevant other orders, see below), this is a complete list
that demonstrates the simplicity of this part of the numerics, and at
the same time it indicates exactly the type of stencils that the new
Kokkos kernels implement. Overall, profiling indicates that the
non-local stencil operations as implemented in \bam\ do not represent
a bottleneck, since the non-local communication between grids is in
general more costly.

\paragraph*{Grids.}
A grid on level $l$ with spacing $h = h_l$ that covers the interval
$[x_0, x_0 + n h]$ in one direction has its points at the cell
centers, $x_i = x_0 + (i + \frac{1}{2}) h$, $i = 0, \ldots, n-1$,
and four buffer points beyond each face, $i = -4, \ldots, -1$ and $i
= n, \ldots, n+3$. We write $f_i = f(x_i)$ and suppress the other
two directions.

\paragraph*{Derivatives.}
First and second derivatives are computed with the centered
fourth-order stencils
\begin{align}
  \p_x f_i \simeq{}& \frac{f_{i-2} - 8 f_{i-1} + 8 f_{i+1} -
    f_{i+2}}{12 h} , \label{eq:d1} \\
  \p_x^2 f_i \simeq{}& \frac{- f_{i-2} + 16 f_{i-1} - 30 f_i + 16
    f_{i+1} - f_{i+2}}{12 h^2} , \label{eq:d2}
\end{align}
and mixed second derivatives by applying Eq.~(\ref{eq:d1}) in two
directions, which gives a stencil of 16 points. The exception are the
advection terms $\beta^k \p_k f$, for which we use lopsided
stencils~\cite{ZloBakCam05,BruGonHan06},
\begin{align}
  \p_x f_i \simeq{}& \frac{- 3 f_{i-1} - 10 f_i + 18 f_{i+1} - 6
    f_{i+2} + f_{i+3}}{12 h} , \; \beta^x > 0 , \label{eq:lop} \\
  \p_x f_i \simeq{}& \frac{- f_{i-3} + 6 f_{i-2} - 18 f_{i-1} + 10 f_i
    + 3 f_{i+1}}{12 h} , \; \beta^x < 0 . \nonumber
\end{align}

\paragraph*{Dissipation.}
Kreiss-Oliger dissipation~\cite{KreOli73,GusKreOli95} is added to
the right-hand sides of $\tilde\gamma_{ij}$, $\chi$, $\tilde A_{ij}$,
$K$, and $\tilde\Gamma^i$, i.e., $\p_t f = \ldots + Q f$. The
lapse, the shift, and $B^i$ are evolved without dissipation. The dissipation
operator $Q$ is
\begin{equation}
  Q = (-1)^{r-1} \frac{\sigma h^{2r-1}}{2^{2r}} (D_+)^r (D_-)^r,
\end{equation}
for a scheme of order $2r-2$, where $D_\pm f_i = \pm(f_{i\pm 1}-f_i)/h$
are the one-sided differences. For a fourth-order scheme ($r=3$),
$Q$ is given by
\begin{align}
  Q f_i ={}& \frac{\sigma h^5}{64} (D_+)^3 (D_-)^3 f_i \nonumber \\
  ={}& \frac{\sigma}{64 h} \big( f_{i-3} - 6 f_{i-2} + 15 f_{i-1}
  - 20 f_i \nonumber \\
  & \qquad + 15 f_{i+1} - 6 f_{i+2} + f_{i+3} \big) , \label{eq:ko}
\end{align}
and the contributions of the three directions are added. For $\sigma>0$
the shortest-wavelength mode $f_i=(-1)^i$ is damped, $Q f_i = - (\sigma/h) f_i$.
Since~\eqref{eq:ko} is a second-order accurate approximation of
$(\sigma h^5/64)\, \partial_x^6f$, the dissipation converges to
zero at fifth order, thus not reducing the fourth-order convergence
of the scheme.
Equations~(\ref{eq:lop}) and~(\ref{eq:ko}) reach three points
away from the point $i$, which is why three layers of buffer
points have to be filled. The strength $\sigma$ can be chosen
separately for different refinement levels.

\paragraph*{Interpolation between levels.}
Let $F_j$ be the values on the parent grid with spacing $2h$ at the
points $X_j$. Cell faces of the two levels coincide and points never
do. The fine points next to $X_j$ lie at $X_j \pm \frac{h}{2}$, that
is, at a quarter of the coarse spacing, and are obtained by
sixth-order Lagrange interpolation with six points,
\begin{align}
  f\big(X_j + \tfrac{h}{2}\big) \simeq{}& \frac{1}{8192} \big( 77
  F_{j-2} - 693 F_{j-1} + 6930 F_j \nonumber \\
  & + 2310 F_{j+1} - 495 F_{j+2} + 63 F_{j+3} \big) , \label{eq:prolong}
\end{align}
with the mirror image for $X_j - \frac{h}{2}$. In the other direction
a coarse point lies midway between two fine points,
\begin{align}
  F\big(x_i + \tfrac{h}{2}\big) \simeq{}& \frac{1}{256} \big( 3 f_{i-2}
  - 25 f_{i-1} + 150 f_i \nonumber \\
  & + 150 f_{i+1} - 25 f_{i+2} + 3 f_{i+3} \big) . \label{eq:restrict}
\end{align}
In three dimensions the one-dimensional operations are applied in
successive directions, which involves $6^3$ points. With
Eq.~(\ref{eq:prolong}) the three layers of fine buffer points at a
refinement boundary reach into the fourth layer of buffer points of
the parent and not beyond, which is the reason for four layers
(Sec.~\ref{sec:refbnd}). The interpolation to arbitrary points, for
the spheres and the punctures, uses the same six-point Lagrange
polynomials with weights computed for the given position.

\paragraph*{Time integration.}
For the typical evolutionary system $\p_t u = \mathcal{F}(u)$, a fourth-order explicit
Runge-Kutta (RK4) update from the state $u_n$ at time $t_n = t_0 + nH$ to
$u_{n+1}$ at time $t_{n+1} = t_n + H$ reads
\begin{equation}
  u_{n+1} = u_n + \frac{H}{6} \big( k_1 + 2 k_2 + 2 k_3 + k_4 \big),
  \label{eq:rk4}
\end{equation}
where $k_1 = \mathcal{F}(u_n)$, $k_2 = \mathcal{F}(u_n +
\frac{H}{2} k_1)$, $k_3 = \mathcal{F}(u_n + \frac{H}{2} k_2)$, $k_4 =
\mathcal{F}(u_n + H k_3)$. Stability, then, imposes a limitation on how large
$H$ can be via the Courant-Friedrichs-Lewy (CFL) factor $a_{\rm CFL}$ as $H = a_{\rm CFL} h$,
with typical $a_{\rm CFL}$ of $0.25$ to $0.5$ for RK4 in numerical-relativity applications.

Therefore, stable (and substantially faster) time evolutions may be achieved by means of
subcycling in time, i.e., by allowing coarser levels to advance in larger time steps. In this case,
the concern becomes the consistent (in time) filling of buffer points across coarse/fine boundaries.

Different from \BAM, where three distinct time levels were stored to form an in-time interpolation,
here we resort to dense output~\cite{Hor83,Sha85,HaiNorWan93,FokRos08}. For concreteness, we briefly describe dense output for
the RK4 integrator~\cite{McCCol11}, closely following~\cite{Mon15}, where it is applied to FD numerical-relativity
simulations of vacuum spacetimes within the BSSN formulation (see also~\cite{JiHaaZlo25, PalAlt25} for more recent implementations,
and~\cite{GasDumHin11} for spectral methods).

With time steps per level, the stages of the parent
define the solution at intermediate times $t_n + \theta H$, $0 \leq
\theta \leq 1$, through the dense output of RK4, which is a
third-order time interpolator of the form
\begin{align}
  P(\theta) ={}& u_n + H \big[ b_1 k_1 + b_2 (k_2 + k_3)
     + b_4 k_4 \big] , \label{eq:dense} \\
  b_1 ={}& \theta - \tfrac{3}{2} \theta^2 + \tfrac{2}{3} \theta^3 ,
  \quad b_2 = \theta^2 - \tfrac{2}{3} \theta^3 , \nonumber \\
  b_4 ={}& - \tfrac{1}{2} \theta^2 + \tfrac{2}{3} \theta^3 . \nonumber
\end{align}
Thus, $\theta = 0$ corresponds to the coarse solution at $t_n$, while $\theta = 1$ is the coarse solution at $t_{n+1}$.

With refinement ratio $2$, a fine level takes two steps of size $\tau = H/2$ during one step of
its parent. At first glance, evaluation of $P$ at the fine stage times is the natural choice. However,
doing so introduces an inconsistency between the fine stage state and the filled fine stage buffers. For instance,
stages~2 and~3 yield the same interpolant at $\tau/2$, whereas the fine RK stages would be evaluated at different states.
Thus, its usage in the fine solution would lead to reduced order.

Instead, time consistency between filled buffers and evolved states
is enforced at a fine step starting at $\theta$ with the appropriate Taylor expansion
\begin{align}
  Y_1 ={}& P , \qquad Y_2 = P + \tfrac{\tau}{2} P' , \label{eq:stages} \\
  Y_3 ={}& P + \tfrac{\tau}{2} P' + \tfrac{\tau^2}{4} P''
     + \tfrac{\tau^3}{16} \big( P''' - G \big) , \nonumber \\
  Y_4 ={}& P + \tau P' + \tfrac{\tau^2}{2} P''
     + \tfrac{\tau^3}{8} \big( P''' + G \big) , \nonumber
\end{align}
where $Y_{1,2,3,4}$ are the buffers consistent with each fine stage, primes denote time derivatives of $P$ at $\theta = 0~(1/2)$ for the first (second) fine
step, and $G = 4(k_3 - k_2)/H^2$. Note that all coefficients are fixed numbers, so that each of
the eight fills during a coarse step is a linear combination of
$u_n$ and $k_1, \ldots, k_4$ of the parent, followed by
Eq.~(\ref{eq:prolong}).

\paragraph*{Puncture tracking.}
The position $x_{\rm p}$ of a puncture obeys $\dot x^i_{\rm p}
  = -\beta^i(x_{\rm p})$. After the fields have been evolved from $t_n$ to
  $t_{n+1} = t_n + \Delta t$, the position is updated by
\begin{align}
  x^{(0)}_{\rm p} ={}& x^n_{\rm p} - \Delta t\, \beta^n ,
  \label{eq:track} \\
  x^{(j+1)}_{\rm p} ={}& x^n_{\rm p} - \frac{\Delta t}{2} \big[
    \beta^n + \beta\big(t_{n+1}, x^{(j)}_{\rm p}\big) \big] ,
  \quad j = 0, 1, 2 , \nonumber
\end{align}
and $x^{n+1}_{\rm p} = x^{(3)}_{\rm p}$, where $\beta^n = \beta(t_n,
x^n_{\rm p})$ is kept from the step before, and the index of the shift
is suppressed. The shift at the new time is interpolated to $x^{(j)}_{\rm
p}$ from the evolved fields. This is an iterated Crank--Nicolson scheme,
as also used for puncture tracking in~\cite{BruGonHan06}.

\paragraph*{Outer boundary.}
In the four layers of buffer points at the outer boundary of the
domain every variable $f$ obeys a radiative condition with far-field
value $f_0$ and speed $v$,
\begin{equation}
  \p_t f = - v\, \frac{x^i}{r}\, \p_i f - v\, \frac{f - f_0}{r} ,
  \label{eq:rad}
\end{equation}
where the derivatives are one-sided fourth-order stencils in the
upwind direction, for $x > 0$
\begin{equation}
  \p_x f_i \simeq \frac{25 f_i - 48 f_{i-1} + 36 f_{i-2} - 16 f_{i-3}
    + 3 f_{i-4}}{12 h} , \label{eq:onesided}
\end{equation}
and the mirror image for $x < 0$. The right-hand side $k_{\rm rad}$
of Eq.~(\ref{eq:rad}) is corrected for the difference between the
radiative and the full right-hand side at the nearest interior point
$R$, assuming a fall-off with $r^{-p}$ and $p = 3$,
\begin{equation}
  k(P) = k_{\rm rad}(P) + \big[ k(R) - k_{\rm rad}(R) \big]
  \Big( \frac{r_R}{r_P} \Big)^{p} . \label{eq:radcorr}
\end{equation}

\paragraph*{Elliptic equations.}
The multigrid solver of Sec.~\ref{sec:mg} discretizes the Laplace
operator with Eq.~(\ref{eq:d2}) on the same grids and with the same
buffer points, and reuses the interpolation of Eq.~(\ref{eq:restrict}) where the
solution is transferred from fine to coarse grids.

\section{Basic tests}\label{sec:tests}

\bam\ was first tested by direct
comparisons with \BAM. The right-hand sides of the evolution equations
are written by the same Mathematica scripts for both codes. For a
single puncture with identical parameters the fields along coordinate
lines agree between \bam\ and \BAM\ to $10^{-12}$ in the interior of
the grids, that is, to round-off.
Other parts of the algorithm were changed
on purpose and can be compared only at the level of their order of
accuracy. The stencils, the interpolation between levels and the
dissipation have the same polynomial order as in \BAM, but the
numerics at refinement boundaries differs in detail, with four layers
of buffer points instead of six and a different order of the exchange
between levels. The outer boundary condition is now discretized at
fourth order. Two elements have improved in order, the multigrid
solver from second to fourth and the interpolation in time for time
steps per level from second to third.

Beyond these comparisons we have run the following tests. A scalar
wave that crosses the boundaries of four nested levels converges to
the exact solution at order $4.1$ to $4.2$ in the $l_2$ and in the
maximum norm, with one time step for all levels and with time steps
per level alike. The single puncture test of~\cite{BruGonHan06} is
stable at three resolutions to $t = 50\,M$. The profiles of the
metric, the lapse and the shift agree with Fig.~1
of~\cite{BruGonHan06} to about one percent, the Hamiltonian
constraint of the initial data converges at fourth order, and at the
end of the run the fields and the constraints on the finest levels
converge at orders $3.8$ to $4.1$.
The wave extraction is tested with the head-on collision of two equal
punctures from rest on the $z$-axis. By axisymmetry only modes with $m
= 0$ are allowed, and by the reflection symmetry only even $l$. The
signal is dominated by the $(2,0)$ mode, with the $(4,0)$ mode at
about 8 percent of its amplitude. The ring-down frequency of the
$(2,0)$ mode is $\omega M = 0.371$ to $0.373$, against $0.3737$ for
the fundamental $l = 2$ mode of Schwarzschild, and the modes with $m
\neq 0$, which vanish by symmetry, stay below one percent of the
signal and fall at fourth order.
Finally, three equal punctures at rest on the corners of a triangle
have a threefold symmetry that the Cartesian grid does not share. The
modes that this symmetry forbids fall faster than $h^4$ once every
puncture is resolved with $m/h \geq 8$ on the finest level, which is
the rule that we apply in the runs with many black holes below. For
four punctures on a square the forbidden modes vanish to
round-off. The calibration for binaries is the subject of
Sec.~\ref{sec:two}.

\section{Collapse of Brill waves}\label{sec:brill}

In our collaboration Brill waves were evolved first with \BAM\ in
moving puncture gauge~\cite{HilBauWey13}, where the evolutions failed
unless the amplitude was small, and then with
\bamps~\cite{HilWeyBru15}, which located the critical amplitude within
an interval of width $1.6 \times 10^{-5}$~\cite{HilWeyBru17}. This
result was confirmed with the adaptive version of
\bamps~\cite{SuaRenCor22}, and three independent codes agree on
it~\cite{BauBruCor23}. One of them is the axisymmetric finite
difference code of~\cite{KhiLed18,LedKhi21}, which with its own
slicing condition bracketed the threshold of this family to $4.697 \pm
0.001$. These results assume axisymmetry, but evolutions of Brill
waves in three dimensions have been done
before~\cite{AlcAllBru99a,HilBauWey13,HilWeyBru15}, although not as a
search for the vacuum threshold at comparable detail.

\subsection{Initial data and setup}\label{sec:brilldata}

Brill data~\cite{Bri59} are time symmetric and axisymmetric, with a
spatial metric that is conformal to a metric determined by a seed
function $q(\rho, z)$. We use the centered family
of~\cite{HilBauWey13,HilWeyBru17}, $q = A \rho^2 e^{-(\rho^2 + z^2)}$,
with the amplitude $A$ as the only parameter. The width of the
Gaussian in $q$ is one, and lengths and times in this section are
given in this unit.
The Hamiltonian constraint is a linear elliptic equation for the
conformal factor. We take its solution from a pseudospectral solver
based on~\cite{DieBru13,AnsBruTic04}, to be described
elsewhere~\cite{AdhLeiMen26},
which writes the coefficients of a spectral expansion to a file. \bam\
evaluates the expansion at every grid point (Sec.~\ref{sec:code}).
Although the data are axisymmetric, they are evolved on a Cartesian
grid in three dimensions without symmetry conditions.

The initial data are checked in three ways. The mass from the far field of
the expansion is $0.0339$ for $A = 1$ and $0.622$ for $A = 4.7$,
in agreement with \cite{AlcBraBru00} and \cite{HilWeyBru17}, respectively.
The Kretschmann scalar at the origin is $215.9$ for $A = 1$ ($216$
in~\cite{HilBauWey13}). Finally, the Hamiltonian constraint evaluated
with the finite differences of \bam\ converges to zero at fourth
order, for weak and for near-critical amplitudes.

\label{sec:brillsetup}

We evolve with BSSN and the fourth-order finite differences of
Sec.~\ref{sec:code}, with one time step for all levels. The gauge is
harmonic slicing with the source term of strength $c = 0.4$ and a damped
harmonic shift with $\eta_S = 6$. The domain is a cube of half-width
24. Refinement is static: five levels of nested boxes about the
origin, with the finest box of half-width $1.5$. Near the threshold
the largest curvature does not occur at the center but on the
symmetry axis, at $|z| \approx 0.7$ to $1.4$. We therefore elongate
the two finest levels along the axis, to half-widths $1.5 \times 1.5
\times 3.0$ and $3.0 \times 3.0 \times 4.5$, which is a matter of
selecting grids of the octree. The three resolutions have $n = 32$,
$40$, and $48$ points per grid, i.e.\ $h_{\rm min} = 0.0234$,
$0.0188$, and $0.0156$, on 576 grids. Moving the outer boundary
from 24 to 48 does not change the results.

The elongated boxes are necessary with static refinement. Without
them, both $A = 4.69$ and $A = 4.70$ fail at $t = 14$, when the spikes
of the curvature on the axis reach the edge of the finest box. Here
the place of the largest curvature was taken from a first run and the
boxes were set by hand, which indicates that for problems of this kind
\bam\ still needs automatic refinement driven by an indicator, as in
\bamps~\cite{RenCorHil23}.

A run is counted as dispersing if, after a sufficiently long
evolution, the largest value of $I$ on the grid has dropped by 4 to 5
orders of magnitude below the maximum reached during the run and
continues to decrease while it travels toward the outer boundaries,
which is the criterion for subcritical data of~\cite{AdhLedCor26}.

Since \bam\ does not have an apparent horizon finder yet, we rely on
simple heuristics to determine collapse.
A run is counted as collapsing if $I$ grows without bound and the
lapse collapses until the run stops. The same combination is used
in~\cite{Pre26} where no apparent horizon is found. The lapse at the
center supports the classification away from the threshold but not
close to it, where even subcritical runs have a near-collapsing lapse
(Sec.~\ref{sec:threshold}). The criterion for collapse is the weaker
of the two. A run can also stop because of numerical error, and a
failure of the code does not by itself imply the formation of a black
hole, which is why studies with a horizon finder classify a spacetime
as supercritical only once an apparent horizon is
found~\cite{HilWeyBru17,SuaRenCor22,AdhLedCor26}.
In particular, a blow-up of the Kretschmann scalar is a flawed
diagnostic, since close to the critical point arbitrarily large
curvature is expected also in subcritical data, although as a
spacetime scalar it is preferable to the collapse of the lapse, which
is clearly gauge dependent~\cite{HilWeyBru17}. As in these studies,
there is an interval of amplitudes next to the threshold that remains
undecided, where numerical errors leave some uncertainty about the
outcome.

\subsection{Weak and strong waves}\label{sec:brillweak}

For $A = 1$ the wave disperses within a few time units. The lapse at
the center dips to $0.94$ and returns. This case has been published
with \BAM\ and \bamps\ and serves as the basic test. In pure
harmonic gauge with $\eta_S = 1$ the metric component $\gamma_{xx}$
along the $x$-axis has the shape and the values of Fig.~6
of~\cite{HilWeyBru15}, and the Kretschmann scalar at the origin
follows~\cite{HilWeyBru17}. Three resolutions with $n = 16$, $24$,
and $32$ show self-convergence of the metric, of $\chi$, and of the
lapse along both axes at orders between $3.2$ and $4.6$.

\begin{figure*}[t]
  \centering
  \includegraphics[width=0.85\textwidth]{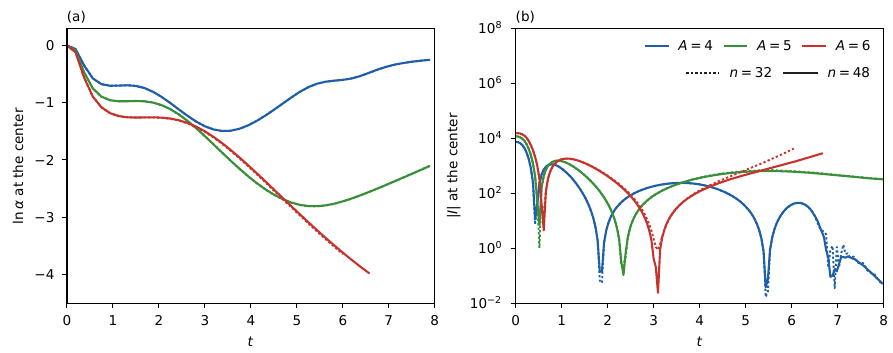}
  \caption{Strong Brill waves, $A = 4$, $5$, and $6$: the logarithm
    of the lapse (a) and the absolute value of the Kretschmann
    scalar (b) at the center against time, in harmonic gauge with
    $\eta_S = 6$, with $n = 32$ (dotted) and $n = 48$ (solid). The
    curves agree with Fig.~1 of~\cite{HilWeyBru17}.}
  \label{fig:strong}
\end{figure*}

For strong waves, $A = 4$, $5$, and $6$, we compare the lapse and $I$
at the center with Fig.~1 of~\cite{HilWeyBru17}
(Fig.~\ref{fig:strong}). These runs use a domain of
half-width 12 with four levels. They agree to plotting accuracy up
to $t = 8$ for $A = 4$ and $5$, and up to $t = 5$ for $A = 6$, where
the two resolutions of \bam\ begin to differ. For $A = 4$,
which is subcritical, the curvature eventually decays as the wave
disperses. For the supercritical amplitudes it grows off the center, on
a ring about the axis at a distance of $0.8$ to $1.1$, as described
in~\cite{HilWeyBru17}, and ends the runs.

\subsection{The threshold of collapse and the gauge}\label{sec:threshold}

\begin{figure*}[t]
  \centering
  \includegraphics[width=0.85\textwidth]{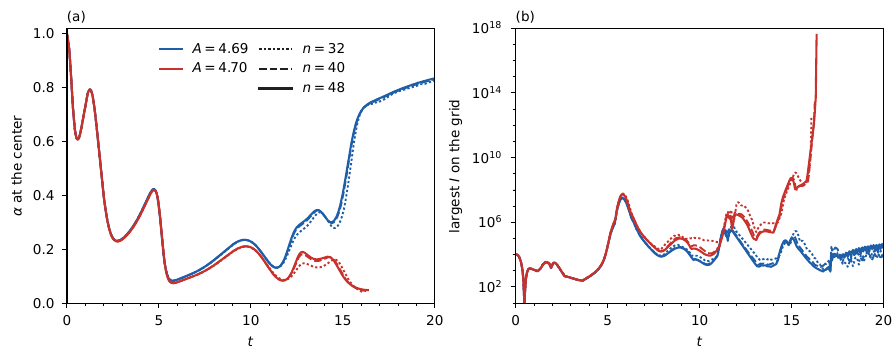}
  \caption{Brill waves on both sides of the threshold: $A = 4.69$
    (blue), which disperses, and $A = 4.70$ (red), which collapses,
    at three resolutions. (a) The lapse at the
    center. (b) The largest value of the Kretschmann scalar on the
    grid. The two amplitudes are hard to tell apart on these scales
    until $t \approx 7$.
    After the third strong-field event near $t = 15$ the curvature of
    $A = 4.70$ diverges.}
  \label{fig:crit}
\end{figure*}

\begin{table}[b]
  \caption{Brill waves near the threshold at three resolutions ($n$
    points per grid). For $A = 4.69$: the peak of the largest
    Kretschmann scalar, which occurs at $t = 5.81$, and the lapse at
    the center at $t = 20$. For $A = 4.70$: the coordinate time at
    which the run ends with a collapsed lapse. Last column: the largest
    amplitude that disperses
    and the smallest that collapses among the amplitudes run, as
    classified at $t = 20$.}
  \label{tab:brill}
  \begin{ruledtabular}
  \begin{tabular}{ccccc}
    $n$ & $I_{\rm max}/10^7$ & $\alpha_c(20)$ & $t_{\rm coll}$ &
    threshold \\
    \hline
    32 & 3.362 & 0.824 & 16.12 & 4.693, 4.694 \\
    40 & 3.101 & 0.830 & 16.31 & 4.6945, 4.69475 \\
    48 & 3.069 & 0.834 & 16.41 & 4.69475, 4.695 \\
  \end{tabular}
  \end{ruledtabular}
\end{table}

The critical amplitude of this family is $A_* \simeq 4.6967$, from
axisymmetric evolutions with \bamps~\cite{HilWeyBru17,SuaRenCor22} and
in agreement between three codes~\cite{BauBruCor23}. We first
reproduce the bracket $[4.69, 4.70]$ of~\cite{HilWeyBru17}. At all
three resolutions $A = 4.69$ disperses and $A = 4.70$ collapses
(Fig.~\ref{fig:crit}, Table~\ref{tab:brill}).
In Fig.~\ref{fig:crit} the two runs are hard to tell apart until $t
\approx 7$ and separate slowly afterwards, although the peak curvature
of the first event already differs by a factor of $1.8$.
Both pass through three strong-field events, near
$t = 6$, $12$, and $15$, in which the lapse at the center falls to
about $0.1$. The curvature peaks on the axis in the first and third
event, and on a ring in the equatorial plane in the second. The first
event is
the strongest for $A = 4.69$, $I = 3.1 \times 10^7$ at $t =
5.8$ and $|z| = 1.35$.
Its peak value changes by 8 percent from $n =
32$ to $40$ and by 1 percent from $n = 40$ to $48$. That the first
event is not surpassed by the later ones was also found for this
family in~\cite{LedKhi21}.
For $A = 4.70$ the first peak is $5.4 \times 10^7$ at $|z| = 1.30$ for
$n = 48$, within 2 percent of the $5.5 \times 10^7$ at $z = 1.25$
of~\cite{HilWeyBru17}.

In the later events the curvature of $A = 4.69$ is two orders of
magnitude lower.  After $t = 16$ it stays near $10^4$, and the lapse
returns to $0.83$.
Since the pulse travels out sufficiently,
  we can still confidently classify the data as subcritical.
  Subcritical data displaying such post-peak oscillations have been found
  in previous studies, where they were
  attributed to reflections of either the outer boundary or the refinement
  boundary.
These kinds of numerical oscillations that remain in the computational
domain after the strongest peak can be seen in Fig.~8
in~\cite{AdhLedCor26} for the \texttt{prague} code, for example, that
has somewhat similar grid structures, though in axisymmetry. The
resultant feature appears in the vertical time direction and is less
prominent in native coordinates in the left plot, but becomes really
prominent in the adaptive coordinates on the right plot in that
figure.

For $A = 4.70$ each event is stronger than the one before. The
curvature on the axis, at $|z| \approx 0.7$ to $0.9$, grows from $t =
15$ on without bound, and the run ends at $t = 16.12$, $16.31$, and
$16.41$ at the three resolutions. This is the coordinate time at
which the lapse has collapsed and the run stops.
However, this is not necessarily the time at which the horizon forms.
For the same amplitude,
\cite{HilWeyBru17} first finds an apparent horizon at $t = 15.0$ and
follows the evolution until it fails at $t \simeq 16.6$. We do not
expect the time of the first apparent horizon and the time of the
collapse of the lapse to agree, since they mark different events. The
times at which the two computations end can be compared at high
resolution, however, and ours approach the value of the spectral code
with resolution.

Next, we tune the amplitude. Close to the threshold the lapse at the
center is not a reliable indicator, since the collapse starts off the
center~\cite{HilWeyBru17,SuaRenCor22}: for an amplitude just above the
threshold the lapse at the center rises again while the curvature on
the axis at $|z| \approx 1.2$ diverges. Classifying by the curvature
at $t = 20$, the switch from dispersal to collapse drifts with
resolution, see Table~\ref{tab:brill}.
The threshold of the
finite difference runs is thus located to $2.5 \times 10^{-4}$ at
the two higher resolutions, it rises with resolution, and at
the highest resolution it lies $2 \times 10^{-3}$, or four parts in
$10^4$, below the a priori known $A_*$.
The collapsing runs closer to the threshold do not behave like those
further from it, such as $A = 4.70$.  They stop abruptly, with the lapse
at the center near $0.7$ and $I$ of order $10^6$ to $10^7$ on the
axis, and at $n = 40$ and $48$ at the same time $t = 17.53$ for
different amplitudes.

Table~\ref{tab:brill} shows how increasing the resolution causes the
threshold bounds to drift to higher amplitudes, which implies a more
accurate estimation of the highest dispersing run, and a correction of
the lowest collapsing run. Accurately classifying collapsing runs is
an expected obstacle as we are not yet using a horizon finder and
near-threshold dispersing simulations that stop due to other
limitations can be heuristically wrongly classified as collapsing. We
suspect these limitations to be resolution and gauge.

Just below $A_*$ the subcritical solution develops curvature peaks on
the axis that the present grids do not resolve, and a run that should
disperse fails instead. The amplitudes between the threshold found
here and the known $A_*$ are therefore the undecided interval of our
runs in the sense of Sec.~\ref{sec:brilldata}: by our heuristics alone
these runs would count as collapse, and it is the spectral result for
$A_*$ that identifies them as numerical failures.
For comparison, the axisymmetric finite difference result
of~\cite{LedKhi21} quoted above has an uncertainty of $0.001$, so that
the present 3d runs are at about the accuracy of the existing finite
difference result and not beyond it. The axisymmetric spectral runs
that determine $A_*$ within $1.6 \times 10^{-5}$ use a mean grid
spacing of about $0.002$ near the center~\cite{HilWeyBru17}, eight
times finer than ours, and adapt the grid as the solution evolves.
What the 3d runs show is that fourth-order finite differences on a
static refined grid, without symmetry assumptions, reach the threshold
to better than one part in a thousand in runs of one to two
hours as opposed to 24-hour runs in axisymmetry on
CPUs.
Adding an apparent horizon finder is the immediate next step for a
further study of the threshold.

\label{sec:brillgauge}

The choice of gauge is a key factor that decides whether a
near-critical run can be followed at all, see
also~\cite{Pre26}. With pure harmonic slicing
and the harmonic shift the run at $A = 4.69$ fails at $t = 13.7$. The
time of failure converges with resolution, which points to a
coordinate singularity of the continuum gauge and not to a numerical
instability. The source term in the slicing removes this failure, and
it is the gauge of all the runs discussed above.
Increasing the damping of the shift through $\eta_S$ delays the
failure but does not remove it, as observed with
\bamps~\cite{HilWeyBru17}. A gauge that lets a subcritical run
proceed is not sufficient, however. With a shock-avoiding slicing
condition (see \cite{BauHil22}) and a gamma driver shift both $A = 4.69$ and $A = 4.70$
disperse at $n = 32$ and $40$, which contradicts the known
threshold.
The supercritical side has to be tested for every gauge.  The gauge
also affects what is seen of a strong-field event.  For $A = 4.69$
with pure harmonic slicing ($c = 0$), the peak of $I$ in the event
near $t = 11$ is $2.9 \times 10^7$ with the harmonic shift and
$3.4 \times 10^5$ with the gamma driver shift at $n = 32$, differing by a
factor of 85.
With the shock-avoiding slicing, the gamma driver shift gives the same
peak, so that the shift and not the slicing makes the difference, a
common sign of coordinate singularities. At $n = 40$ the first value
is unchanged and the second has doubled, so that the event is not
resolved with the gamma driver shift on these grids, and part of the
difference is resolution. A difference of this kind is no
contradiction to $I$ being a scalar, since the two runs do not sample
the same points of spacetime (Sec.~\ref{sec:equations}).

\section{Two black holes}\label{sec:two}

\begin{figure*}[t]
  \centering
  \includegraphics[width=0.8\textwidth]{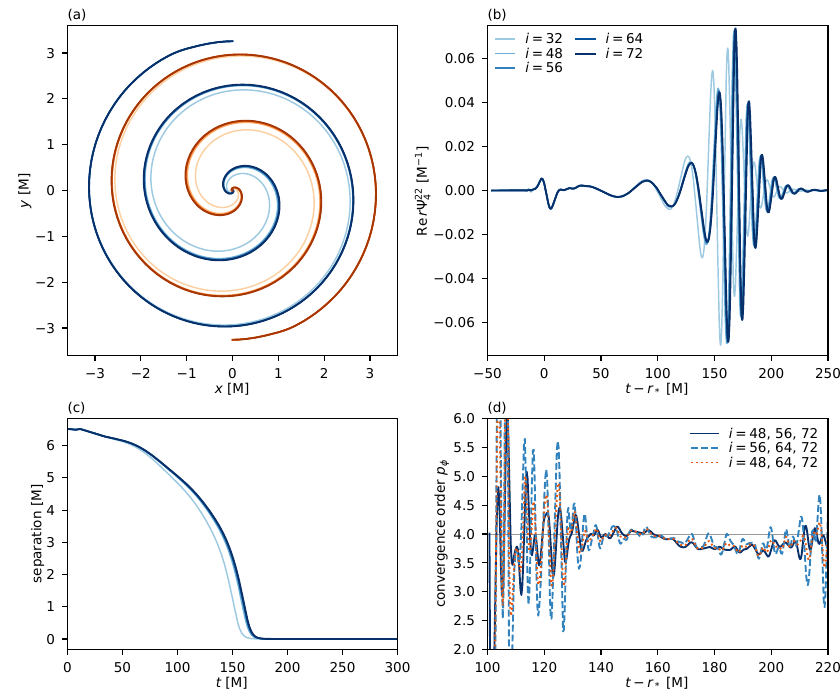}
  \caption{
      The binary R1 at the five resolutions of
      Table~\ref{tab:r1}. (a) The tracks of the two punctures
      (blue and orange). (b) The real part of
      the $(2,2)$ mode of $\rPsi$, extracted at $r = 40$, against
      retarded time. (c) The coordinate separation of the punctures,
      cf.~Fig.~\ref{fig:dist100}. (d) The order of convergence
      $p_\phi$ of the phase of this mode, measured from three
      resolutions each.
  }
  \label{fig:r1waves}
\end{figure*}

\subsection{Numerical setup}\label{sec:r1setup}

As the basic test for binaries we repeat the calibration run of
\cite{BruGonHan06}, which uses the initial data of the run ``R1''
of~\cite{BakCenCho06c}. Two punctures with mass
parameters $m_1 = m_2 = 0.483$ are placed on the $y$-axis at $y = \pm
3.257$ with momenta $p_x = \mp 0.133$. The data are solved with the
multigrid solver of \bam\ on the grids of the evolution, which gives
$M_{\rm ADM} = 0.9957$ and $J = 0.8664$ ($0.996$ and $0.866$
in~\cite{BruGonHan06}). The binary completes about $1.8$ orbits before
it merges.

The grid follows the setup of~\cite{BruGonHan06} as far as an octree
of identical grids allows. There are nine levels. The outer levels are
static cubes about the origin, the inner levels consist of one box of
grids about each puncture. There are five resolutions, from $h_{\rm
  min} = M/25.6$ to $M/57.6$ on the finest level. We label them by $i
= 32$, $48$, $56$, $64$, $72$, with $h_{\rm min} = 1/(0.8\,i)$.  The
outer boundary is at $320\,M$.
The boxes are four root grids wide, which makes the finest box
$2.5\,M$ wide, twice the width used in~\cite{BruGonHan06}.  The boxes
move with the punctures, whose positions are integrated by the
tracker, and the grid is rebuilt at every output step. The gauge is
given in (\ref{eq:lapse}) to~(\ref{eq:B}) (with the advection terms in
all three equations), and $\eta = 2/M$. The lapse is precollapsed. The
factor of the dissipation is $\sigma = 0.1$ on the fine levels and
$0.5$ on the levels 0 to 3, where the waves are extracted.

\label{sec:r1bo}

The runs use time steps per level with $\Delta t = h/4$. The buffer
points of a fine level are filled from the dense output of the RK4
step of its parent, as described in Sec.~\ref{sec:disc}.
The levels 0 to 5 share the step of level 5,
in the same way as the time step was frozen on the three outermost
levels in~\cite{BruGonHan06}, where the Courant factor was $1/2$.
For $i = 32$, $48$, $64$ we repeated the runs with fewer levels
sharing a step, and with one time step $\Delta t = h_{\rm min}/4$ for
all levels. Between the two choices of shared levels the phase of the
wave differs by at most $6.5 \times 10^{-3}$, which is small compared
to the difference between resolutions. With one time step for all
levels, at $i = 32$ the peak of the wave and the radiated energy
differ by less than $0.1$ percent, at $i = 48$ the peaks differ by
$0.004$ percent, and the ADM integrals agree to three or four digits
at the end of the runs. With time steps per level the runs are faster
by a factor of $2.5$.

\subsection{Results}\label{sec:r1waves}

\begin{figure*}[t]
  \centering
  \includegraphics[width=\textwidth]{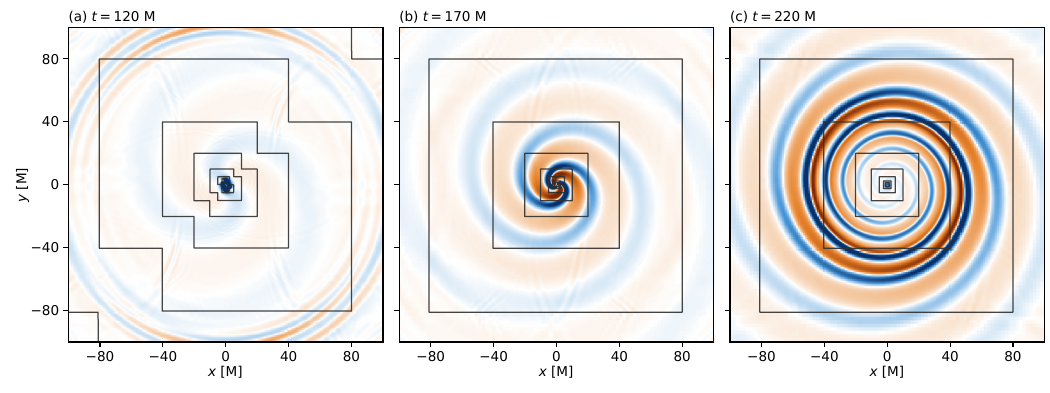}
  \caption{Gravitational waves of the binary R1 in the orbital
      plane shortly before the merger, at the merger, and during the
      ring-down, for $i = 72$. The color shows $r\,\mathrm{Re}\,\Psi_4$
      with the same scale in all panels, from $-0.02$ (blue) to $0.02$
      (orange). The lines mark the boundaries of the refinement
      levels. At $t = 120\,M$ the boxes about the two punctures are
      still separate, and the pulse of the initial data is leaving the
      domain shown. With two separate boxes the nesting of the octree
      widens the coarser levels on one side, and after the merger the
      levels are nested squares.
  }
  \label{fig:r1spiral}
\end{figure*}

\begin{table}[b]
  \caption{The binary R1 at five resolutions. Given are the time
    $t_\alpha$ at which the lapse at the center drops below $0.3$, the
    number of orbits up to that time, the peak of $|\rPsi^{22}|$ at $r
    = 40$ and its retarded time, the energy radiated through $r = 40$
    in percent of $M_{\rm ADM}$, the number of GPUs (A100) and the
    wall time for $T = 300\,M$.}
  \label{tab:r1}
  \begin{ruledtabular}
  \begin{tabular}{cccccccc}
    $i$ & $t_\alpha$ & orbits & peak & $t - r_*$ & $E_{\rm rad}$ &
    GPUs & hours \\
    \hline
    32 & 147.50 & 1.71 & 0.07108 & 156.93 & 3.37 & 4 & 0.5 \\
    48 & 155.00 & 1.79 & 0.07463 & 164.86 & 3.57 & 8 & 1.2 \\
    56 & 156.25 & 1.81 & 0.07495 & 165.88 & 3.59 & 8 & 1.9 \\
    64 & 156.25 & 1.80 & 0.07504 & 166.32 & 3.60 & 12 & 2.5 \\
    72 & 156.25 & 1.79 & 0.07509 & 166.57 & 3.60 & 16 & 2.8 \\
  \end{tabular}
  \end{ruledtabular}
\end{table}

Table~\ref{tab:r1} summarizes the five runs. As one measure of the
merger time we use the time $t_\alpha$ at which the lapse at the
center drops below $0.3$, as in~\cite{BruGonHan06}. It is sampled
every $1.25\,M$. At the three highest resolutions $t_\alpha =
156.25\,M$ after about $1.80$ orbits, and $3.60$ percent of $M_{\rm ADM}$
is radiated through the sphere at $r = 40$. The peak of the $(2,2)$
mode is located by a parabola through three output times. Its
retarded time converges at fourth order for $i \ge 48$, with measured
orders $4.5$ for $i = 48$, $56$, $72$ and $4.0$ for $i = 56$, $64$,
$72$, and a Richardson extrapolated value of $167.0$. The run with $i
= 32$ is less accurate. At $r = 40$ it has fewer than five points per
wavelength of the ring-down, and peak and energy are low by about 5
and 6 percent. Its phase is still consistent with fourth order when
combined with $i = 48$ and $64$.
Figure~\ref{fig:r1waves} shows the $(2,2)$ mode of $r \Psi_4$
and the puncture tracks.
Also shown is the convergence of the phase $\phi$ of the mode,
$\rPsi^{22} = A e^{-i\phi}$, computed as the three-level estimate
of the order of convergence, $p_\phi$, for different combinations of
resolutions. From $t - r_* = 130\,M$ through
merger and ring-down $p_\phi$ stays between $3.4$ and $4.5$ for the
three combinations of the runs with $i \geq 48$. At earlier times the
phase differences are about $0.01$ and too small to determine an
order.
Figure~\ref{fig:r1spiral} shows the wave in the orbital plane together
with the refinement structure.

After the merger the puncture spheres find the mean expansion to
vanish at the coordinate radius $0.894$. On this sphere the
irreducible mass is $0.8944$ and the spin $0.6350$, which gives a
mass of $0.9623$ and $a/M = 0.686$ for the remnant. These numbers
change by at most one unit in the last digit for $i \ge 48$.
The balance of the initial data and
the radiation through $r = 40$ gives $M = 0.960$, $J = 0.630$ and
$a/M = 0.684$ at $i = 64$.

These results are consistent with \cite{BruGonHan06}. There the
binary completes about $1.8$ orbits, the radiated energy is $3.52$
percent when extrapolated in the extraction radius with a $1/r^2$
term, with a difference of about $2$ percent at $r = 40$, and the
remnant has $J = 0.634$ and $a/M = 0.688$ from the surface integral
and $a/M = 0.683 \pm 1$ percent from the ring-down.

\section{Three and four black holes}\label{sec:three}

\begin{figure*}[t]
  \centering
  \includegraphics[width=\textwidth]{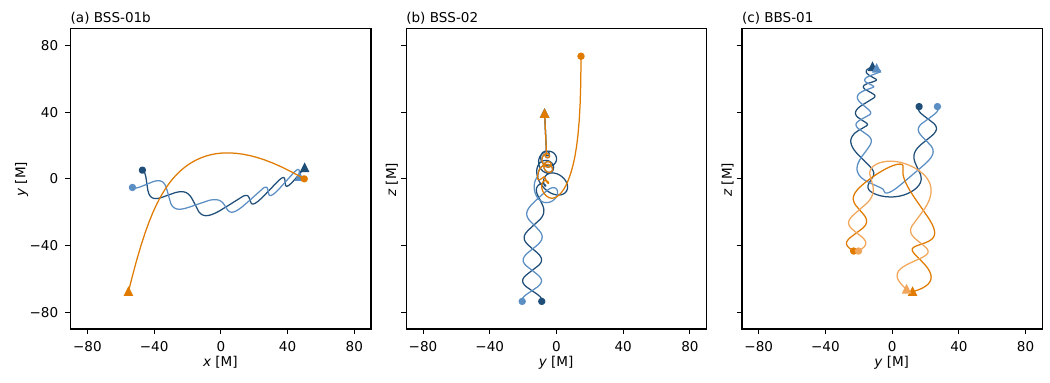}
  \caption{
      Puncture tracks of three encounters at $h_0 = 20$,
      in the plane of the motion. (a) BSS-01b, a weak scattering
      without merger. (b) BSS-02, a double merger, in which the
      single black hole captures one member of the binary and the
      other member merges with the remnant later
      (Sec.~\ref{sec:bss02}). (c) BBS-01, two binaries, without
      merger until the end of the run. The binary is shown in blue,
      the single black hole or the second binary in orange. Dots mark
      the start, triangles the end of the tracks.}
  \label{fig:tracks}

  \vspace{0.5em}

  \includegraphics[width=\textwidth]{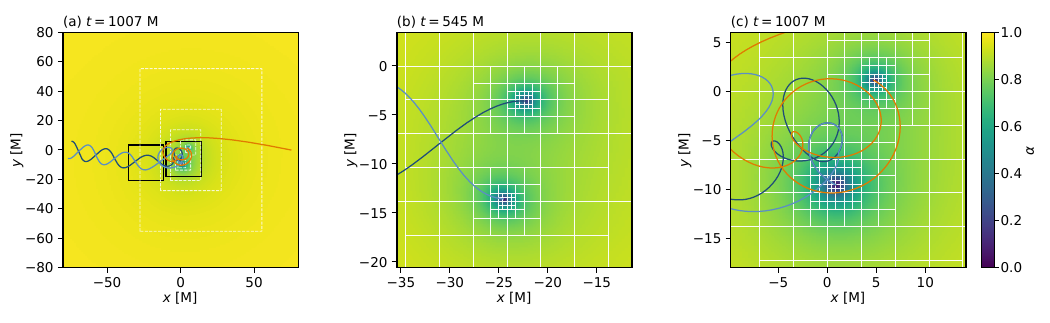}
  \caption{
    The grid of BSS-03 at $h_0 = 20$ in the plane $z = 0$, colored by
    the lapse. (a) The region around the origin at
    $t = 1007\,M$ with the tracks up to that time, the boundaries of
    the refinement levels (white), and the windows of (b) and (c) in
    black.  (b) The binary at $t = 545\,M$, before the encounter, with
    the outlines of the grids of the octree. Each black hole carries
    its own nest of boxes. (c) At $t = 1007\,M$ the members of the
    binary have merged, and the remnant and the single black hole each
    carry a nest of boxes. The orbits are not within the
    $x$-$y$-plane, but at both times all black holes lie within
    $0.2\,M$ of the plane.}
  \label{fig:n34grid}
\end{figure*}

\begin{table}[b]
  \caption{Outcomes of the encounters. Black holes 1 and 2
      are the binary, 3 is the single black hole (for BBS-01, 3 and 4
      are the second binary). Given are the closest approach $d_{\rm
      min}$ of the single black hole (the second binary) to the
      center of mass of the binary and its time, the mergers, and
      the end of the run. Two black holes count as merged when their
      trackers stay closer than $0.1$ times the sum of their masses.
      An asterisk marks
      runs that end because a black hole reaches the static levels. }
  \label{tab:n34}
  \begin{ruledtabular}
  \begin{tabular}{lrrrll}
    Run & $h_0$ & $d_{\rm min}$ & $t$ & mergers at $t$ & end \\
    \hline
    BSS-01b & 24 & 32.2 & 450 & none & 1023* \\
            & 20 & 31.4 & 455 & none & 1054* \\
            & 16 & 31.4 & 456 & none & 1044* \\
    BSS-02  & 24 & 3.6 & 681 & 1+3 1106, +2 1476 & 2200 \\
            & 20 & 4.7 & 683 & 2+3 862, +1 1391 & 2200 \\
    BSS-03  & 24 & 3.7 & 680 & 1+3 748, +2 1002 & 1300 \\
            & 20 & 4.8 & 683 & 1+2 900, +3 1287 & 1300 \\
            & 16 & 6.8 & 687 & 1+2 789, 3 escapes & 1230* \\
    BBS-01  & 24 & 19.6 & 498 & none & 1354* \\
            & 20 & 18.8 & 498 & none & 1426* \\
  \end{tabular}
  \end{ruledtabular}
\end{table}

\subsection{Configurations and setup}\label{sec:bh25setup}

Encounters of three and four black holes were studied with \BAM\ in
\cite{HeiBruDie25}, and before going to more complex systems with $N\geq 10$, we should be able to handle such encounters routinely. We repeat four
of the runs from \cite{HeiBruDie25} with \bam.
The configurations are designed as three-dimensional problems,
e.g.\ a close binary with an orbital plane that is not aligned with the
binary-single orbit. In the binary-single runs (BSS) a binary and a
single black hole start on the $x$-axis at $\mp X$ with momenta $\pm
p$ and impact parameter $b$.  In the binary-binary run (BBS) the
single black hole is replaced by a second binary. All black holes have
equal masses and no spin. Each binary is a quasi-circular binary of
low eccentricity with separation
$11.97\,M$~\cite{TicMar10}. Following \cite{HeiBruDie25}, the unit $M
= 1$ is the mass of one binary, so that each black hole has mass
$0.5$. We consider BSS-01b (weak scattering, $b = 50$, $X = 50$),
BSS-02 (strong encounter, $b = 30$, $X = 75$), BSS-03 (BSS-02 with the
binary rotated, an almost head-on collision), and BBS-01 ($b = 50$, $X
= 50$).

The grids are those of~\cite{HeiBruDie25} mapped to the octree: 11
levels with $h_l = h_0/2^l$, static cubes about the origin on
the levels 0 to 4, and boxes about each puncture on the six finest
levels. We use three resolutions of that work, $h_0 = 24$, $20$, and
$16$, which correspond to $h_{\rm min} = M/43$, $M/51$, and $M/64$
(Table~\ref{tab:n34}). Gauge and dissipation are as
in~\cite{HeiBruDie25} (precollapsed lapse, $\eta = 1$, Kreiss-Oliger
factor $0.5$, and $0.1$ on level 0), and the runs use time steps per
level.
A run ends when a black hole reaches the boundary of the static
levels, $63\,M$ to $84\,M$ from the origin. Figure~\ref{fig:tracks}
shows the BSS-01b, BSS-02, and
  BBS-01 encounters.  Figure~\ref{fig:n34grid} shows how the grid
follows the black holes, for BSS-03 at $h_0 = 20$. Each black hole
carries its own nest of boxes on the six finest levels, and after a
merger one nest follows the remnant.

\subsection{A binary-single encounter and merger}\label{sec:bss02}

BSS-02 is an encounter of a binary black hole system with a third black
hole.  The single black hole reaches the binary after about $680\,M$
and breaks it up. It forms a new, eccentric pair with one member of
the binary, which merges, and the remaining black hole merges with the
remnant later.  This double merger is found at both resolutions, as
in~\cite{HeiBruDie25}, while which member is captured, and when,
changes with resolution, cf.~Table~\ref{tab:n34}.

\begin{figure}[tb]
  \centering
  \includegraphics[width=0.9\columnwidth]{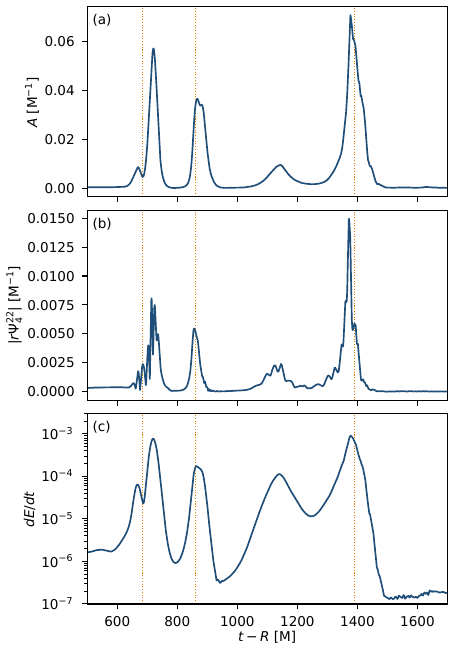}
  \caption{Gravitational waves of BSS-02 at $h_0 = 20$ on the
      sphere $R = 100\,M$ against retarded time. (a) The sum over
      the modes up to $l = 8$, $A = (\sum_{lm} |r \Psi_4^{lm}|^2)^{1/2}$.
      (b) The amplitude of the $(2,2)$ mode. (c) The radiated
      power. The dotted lines mark the closest approach and the two
      mergers.}
  \label{fig:bss02waves}
\end{figure}

Figure~\ref{fig:bss02waves} shows the gravitational waves. Since
the sources move, are off the center, and also accelerate, the power is
spread over many modes, and the amplitude of a single mode such as
$(2,2)$ oscillates rapidly within each burst, as discussed
in~\cite{HeiBruDie25}. The total amplitude of all modes and the radiated
power are smoother, and they show the encounter and the two mergers as
three separate bursts. The burst of the encounter has converged in
the number of modes. That of the second merger, which takes place
$16\,M$ from the origin, has not, and would need more modes or a
sphere about the source.

\subsection{Weak scattering, strong scattering, and the chaotic regime}\label{sec:bss01}

For weak scattering, BSS-01b in Fig.~\ref{fig:tracks},
Ref.~\cite{HeiBruDie25} shows a convergence series of five resolutions
for the $z$ coordinate of the approximate Newtonian center of mass of
the binary, a small oscillation at twice the orbital frequency.
Up to the closest approach \bam\ and \BAM\ agree to two digits.
After the encounter, the curves separate, in both codes.

\begin{figure*}[t]
  \centering
  \includegraphics[width=0.82\textwidth]{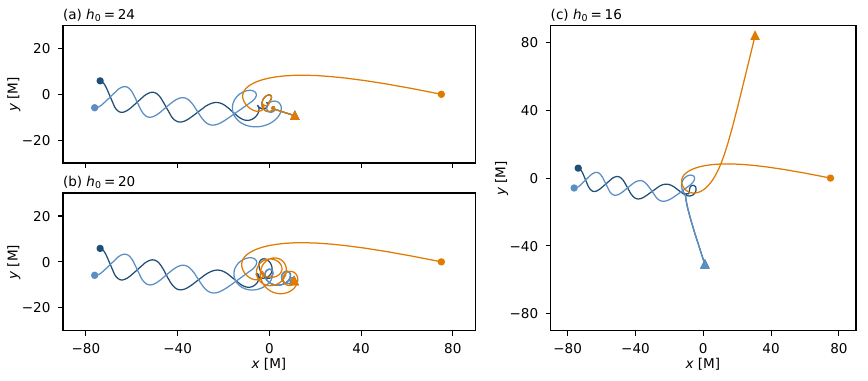}
  \caption{Puncture tracks of BSS-03 at three resolutions. (a) At
      $h_0 = 24$ the single black hole (orange) merges with one
      member of the binary (blue) and the other member follows. (b) At
      $h_0 = 20$ the binary merges first and the single black hole
      follows. (c) At $h_0 = 16$ the binary merges and the single black
      hole escapes. Dots mark the start, triangles the end of the
      tracks.}
  \label{fig:bss03res}

  \vspace{1em}

  \includegraphics[width=0.95\textwidth]{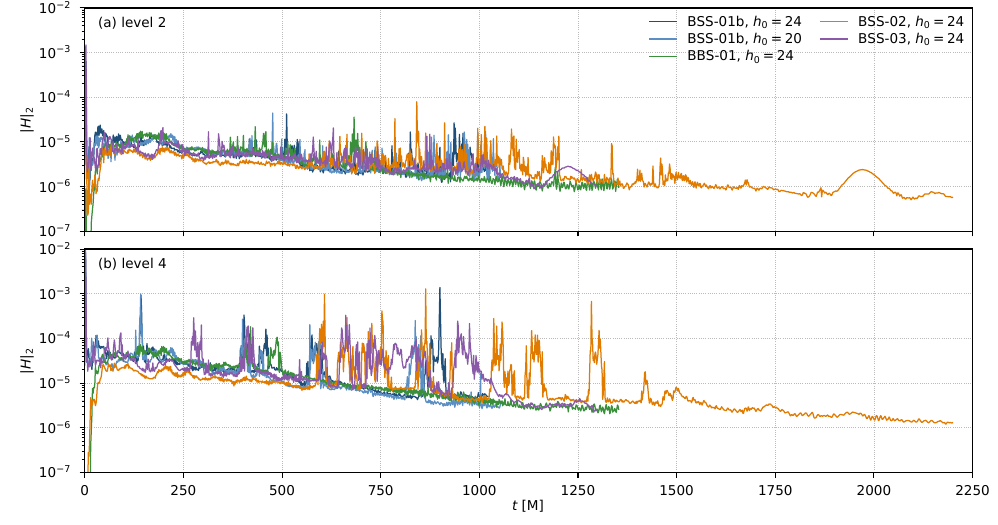}
  \caption{
    The $l_2$ norm of the Hamiltonian constraint on the
    coordinate axes on level 2 (a) and level 4 (b) for the five runs.
    After the initial phase the constraint stays level or decreases
    slowly up to
    $2200\,M$.
  }
  \label{fig:con}
\end{figure*}

Strong encounters are different. Figure~\ref{fig:bss03res}
shows BSS-03 at three resolutions, and the outcome changes. At $h_0 =
24$ the single black hole merges with one member of the binary and
then with the other, at $h_0 = 20$ the binary merges first and then
the single black hole, and at $h_0 = 16$ the binary merges and the
single black hole escapes, as reported in~\cite{HeiBruDie25}.
This is indicative of deterministic chaos: the result depends
sensitively on the parameters of the configuration. A small change can
be a change of the physics, but equally a change of the numerics.

For BSS-03 we can trace the different outcomes back to the phase
of the binary orbit, the angle of the separation of its members in
the orbital plane.
At the encounter
the phase differs by $0.1$ to $0.2$ between the resolutions. A member
of the binary is then displaced by about $1\,M$ along its orbit when
the single black hole passes at a distance of $4\,M$ to $7\,M$.
Several effects of different size contribute, but the different
outcome is apparently not caused by a lack of resolution near the
strongest interaction. It is rather the consequence of a noticeable
difference in phase before the interaction, and given that
difference, a merger in one run and a scattering in another is to be
expected. The runs still remain representative in a qualitative
sense, since a difference in phase from numerical error or from a
different choice of the initial data should sample a similar range of
mergers and scatterings. We plan to study this further in the future.

\label{sec:bbs01}

In BBS-01 two binaries meet, and both are left on eccentric orbits. On
the grid of \cite{HeiBruDie25}, the \bam\ runs end when a black hole reaches
the static levels, before any merger (Fig.~\ref{fig:tracks},
Table~\ref{tab:n34}).
As a final comment on encounters with black holes for $N=3$ and $4$:
While numerical accuracy is limited and there is an inherent
sensitivity to changes in the configurations, particularly in the
chaotic regime of strong encounters, the constraint equations remain
under control, e.g., the Hamiltonian constraint in Fig.~\ref{fig:con}.

\section{Ten and more black holes}\label{sec:many}

\subsection{Black holes along one axis}
\label{sec:ten}

As a simple test of the basic setup and of the puncture parameter
estimates, we consider several punctures starting along one axis at
rest.  We place ten punctures of equal bare mass $m_{\rm b}$ on the
$x$-axis at a distance $d = 16.4\,m_{\rm b}$ from each other and give
each a Bowen-York spin~\cite{BowYor80} $S = \chi_m m_{\rm b}^2$ along
the axis, with spin parameters $\chi_m$ from $0$ to $0.7$. The black
holes merge in a cascade from the ends of the row inward, and the two
halves meet at $t \approx 388\,m_{\rm b}$.
Since the
momentum constraint is linear, the angular momentum of the data is $10
S$, and the final black hole has $J_x = 10 S$ within $0.4$ percent for
all spins. Its dimensionless spin is only about a tenth of that of a
single hole, because the mass adds up while $J/M^2$ does not. The
spins delay the mergers by about 3 percent.

\subsection{Black hole clusters}\label{sec:clusetup}

As already mentioned in Sec.~\ref{sec:intro}, investigations of
systems with $N \geq 10$ black holes in full numerical relativity are
just beginning, see~\cite{BamShaRui25,WuMosVu26}.  The models that we
consider here serve as first numerical examples for \bam, and they are
not intended to represent astrophysically realistic equilibrium
clusters in either Newtonian gravity or general relativity
(cf.~\cite{BamShaRui25}).

The clusters are puncture data for $N$ black holes without spin and
with Bowen-York momenta~\cite{BraBru97,BowYor80}. Such data are
specified by the positions $\vec x_i$, the momenta $\vec p_i$, and the
bare masses of the punctures, given in the Cartesian coordinates of
the conformally flat background metric. We choose these parameters
with Newtonian bookkeeping in the background coordinates.  Distances
are Euclidean coordinate distances, and since the physical masses are
known only after the constraints are solved, the mass scale of the
construction is the bare mass $m_{\rm b}$, which is the same for all
punctures.

The positions are drawn one after the other with uniform
  probability density in the coordinate ball $|\vec x| \leq R_0$. A
  candidate that is closer than $d_0$ to a position already accepted
  is drawn again, so that no two black holes start close to a merger.
  Finally all positions are shifted to the center of mass, which is
  then at the origin. For the momenta we compute the magnitude of the
  Newtonian potential energy of the positions,
\begin{equation}
  W = \sum_{i<j} \frac{m_{\rm b}^2}{|\vec x_i - \vec x_j|} ,
  \label{eq:W}
\end{equation}
and set
\begin{equation}
  \vec p_i = \sigma_p\, \vec g_i , \qquad
  \sigma_p = q \sqrt{\frac{m_{\rm b} W}{3 N}} ,
  \label{eq:pi}
\end{equation}
where the components of $\vec g_i$ are independent standard normal
random numbers, $\sigma_p$ is the width of the momentum distribution,
and $q$ is a velocity scale factor. The mean of the $\vec p_i$ is
subtracted, so that the total momentum vanishes. With the Newtonian
kinetic energy $T = \sum_i \vec p_i^{\,2} / (2 m_{\rm b})$, the virial
ratio is on average $2T/W = q^2 (1 - 1/N)$. For $q = 1$ the cluster
has virial velocities, for $q = 0$ it is at rest (for Newtonian
initial conditions of this kind in $N$-body simulations
see~\cite{BinTre08,Aar03}). All runs shown here
have $q = 1/2$, that is, $2T/W \approx 0.25$. These clusters are not
in equilibrium and fall together.

\begin{figure}[tb]
  \centering
  \includegraphics[width=\columnwidth]{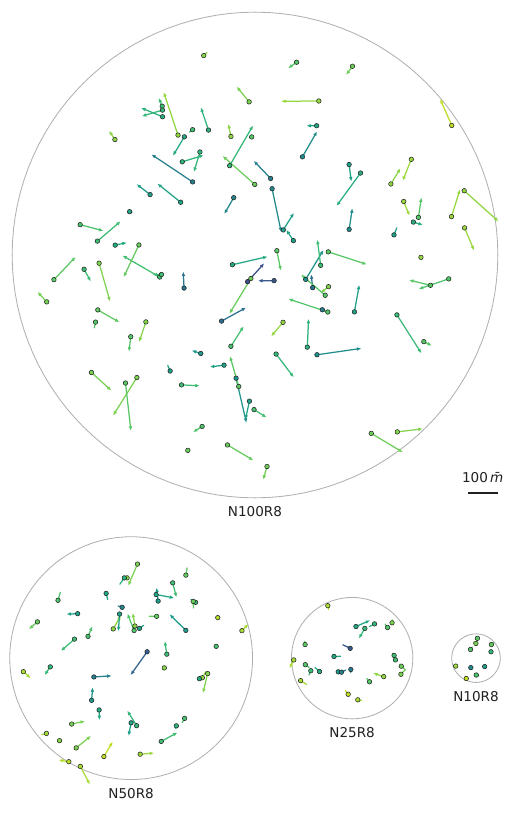}
  \caption{Initial positions of the black holes of the four clusters
    with $R_0 = 8.15\,\Madm$, drawn to one scale and each projected
    along its total angular momentum. The colors give the distance
    from the center. The circles have the radius $R_0$ of the ball in
    which the positions are drawn. A few black holes lie outside,
    since the data are shifted to the center of mass after the draw.
    The arrow at each black hole shows its momentum $\vec p_i$,
    projected into the plane of the figure and drawn as $R_0\, \vec
    p_i / m_{\rm b}$, so that a speed of $0.1$ corresponds to a length
    of $0.1\,R_0$. The arrows have the same typical length relative to
    $R_0$
    in all four clusters, since the clusters have the same velocity
    dispersion.
    The bar is 100 times the mean mass per black hole, $\bar m =
    \Madm/N$.
  }
  \label{fig:config}
\end{figure}

Apart from $N$ the construction has two dimensionless
  parameters, the compactness $N m_{\rm b}/R_0$ and the velocity scale
  factor $q$. They are independent. The virial ratio is fixed by $q$
  for any radius, while the compactness sets the speeds: for a uniform
  ball $W \approx \frac{3}{5} (N m_{\rm b})^2/R_0$, and therefore
  $(\sigma_p/m_{\rm b})^2 \approx q^2 N m_{\rm b} / (5 R_0)$. Our main
  series are four clusters with $N = 10$, $25$, $50$, and $100$ that
  have $R_0 = 8.2\, N m_{\rm b}$, $d_0 = 16.4\, m_{\rm b}$, and $q =
  1/2$ (Fig.~\ref{fig:config}). They have the same compactness and the
  same velocity dispersion, with rms speeds $\sqrt{3}\, \sigma_p /
  m_{\rm b}$ of $0.12$ to $0.14$, while the radius grows in proportion
  to $N$. In this sense they are the
  same cluster sampled with different numbers of black holes.
  For $N = 10$ we use the first draw. For larger $N$ we compared 200
  draws in six quantities, among them the closest pair, the virial
  ratio, the angular momentum, and the time of the first merger in a
  Newtonian integration, and use the draw that is closest to the
  median in all of them, in order to avoid outliers.

The parameters enter the puncture data as they are, and the
  Hamiltonian constraint is solved by multigrid, see
  Sec.~\ref{sec:mg}. The ADM mass of the data, $\Madm$, exceeds $N
  m_{\rm b}$ by $0.3$ to $0.7$ percent. The horizon masses of the
  single black holes are larger, 3 to 7 percent above $\Madm/N$, since
  the binding energy of the cluster lowers its total mass. We define
  the mean mass per black hole,
\begin{equation}
  \bar m = \Madm / N ,
  \label{eq:mbar}
\end{equation}
and give lengths and times of a cluster in units of its mass, $\Madm =
N \bar m$, and of its free-fall time. For the main series $m_{\rm b}
= 0.99\, \bar m$ and $R_0 = 8.15\, \Madm$. In the units of
Sec.~\ref{sec:three}, $\bar m = 0.49$ for all clusters.

\begin{figure*}[p]
  \centering
  \includegraphics[width=0.9\textwidth]{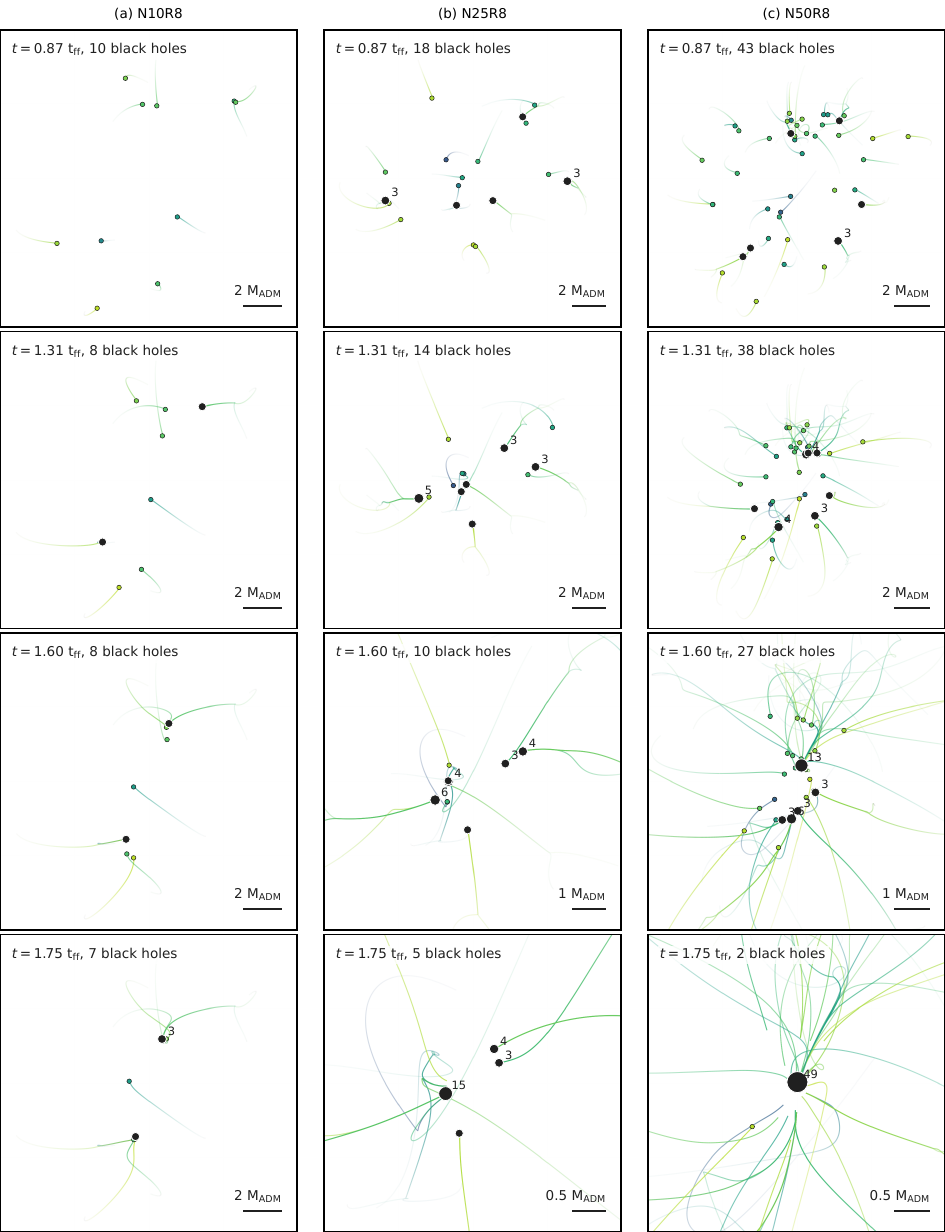}
  \caption{The clusters N10R8 (a), N25R8 (b), and N50R8 (c) at four
    times, seen along the total angular momentum. Colored dots are the
    original black holes, with the color given by the initial distance
    from the center as in Fig.~\ref{fig:config}. Black dots are merger
    products, with the number of original black holes they contain
    from three up. Each puncture is shown with its coordinate track,
    which fades toward earlier times and continues after a merger
    inside the horizon of the product. For $N = 25$ and $50$ the last
    two rows zoom in by factors of two and four.}
  \label{fig:snap3}
\end{figure*}

The free-fall time is that of a uniform ball starting from rest,
\begin{equation}
  \tff = \frac{\pi}{2} \sqrt{\frac{r_{\rm max}^3}{2 \Madm}} \,,
  \label{eq:tff}
\end{equation}
where $r_{\rm max}$ is the largest coordinate distance of a black hole
from the origin after the shift, $8.2$ to $8.6\,\Madm$ for the main
series. In units of $\Madm$ the free-fall time depends on the
compactness only, and it is $26$ to $28\,\Madm$ for all four
clusters. We use $\tff$ as a common scale and not as a prediction.
The formula is Newtonian, and we evaluate it with a coordinate radius
and compare it with the coordinate time of the evolution. With the
areal radius of the ball in place of the coordinate radius it would be
larger by about 20 percent. Since the four clusters agree in compactness and in
$q$, we expect them to evolve alike in units of $\tff$, which is what
we find in Sec.~\ref{sec:collapse}, see Fig.~\ref{fig:count}.

Table~\ref{tab:clu} lists eight runs. The name of a run gives the
number of black holes and the radius, e.g.~N100R8 for $N = 100$ and
$R_0 = 8.15\,\Madm$. The main series is close to the compactness of
the cluster of 25 black holes of \cite{BamShaRui25}, which has an
areal radius of about $10\,\Madm$. Our $R_0$ is a coordinate radius,
which corresponds to an areal radius of about $9\,\Madm$. For $N = 10$
and $25$ we also scale the same draw to larger radii: the positions
are multiplied by a factor $s$ and the momenta by $1/\sqrt{s}$. This
keeps the draw and $q$, lowers the compactness by the factor $s$ and
the speeds by $\sqrt{s}$, and raises the free-fall time by $s^{3/2}$.
This gives the four wider clusters of the table. In comparison,
\cite{BamShaRui25} samples a relativistic equilibrium cluster, which
is centrally concentrated and has a velocity dispersion that depends
on the radius, and they iterate the bare masses until the horizon
masses are equal. Our clusters have uniform positions with a minimum
separation, one velocity dispersion for the whole cluster at half the
virial value, and equal bare masses.

\begin{table}[tb]
  \caption{
      Parameters of the cluster simulations.
      The name gives the number of black
      holes $N$ and the radius $R_0$ of the initial ball. Listed are the
      free-fall time, the time $t_1$ from which one horizon contains
      all black holes, and the horizon mass $M_H$ and the
      dimensionless spin $\chi$ of the final black hole.}
  \label{tab:clu}
  \begin{ruledtabular}
  \begin{tabular}{lrrrccc}
    Run & $N$ & $R_0/\Madm$ & $\tff/\Madm$ & $t_1/\tff$ &
    $M_H/\Madm$ & $\chi$ \\
    \hline
    N10R8 & 10 & 8.15 & 27.2 & 2.14 & 0.991 & 0.144 \\
    N10R12 & 10 & 11.95 & 48.2 & 1.98 & 0.985 & 0.187 \\
    N10R20 & 10 & 19.94 & 104.0 & 1.97 & 0.970 & 0.236 \\
    N25R8 & 25 & 8.15 & 26.2 & 2.19 & 0.978 & 0.114 \\
    N25R12 & 25 & 11.93 & 46.4 & 2.22 & 0.970 & 0.138 \\
    N25R18 & 25 & 17.92 & 85.5 & 2.27 & 0.967 & 0.143 \\
    N50R8 & 50 & 8.15 & 26.7 & 1.78 & 0.980 & 0.087 \\
    N100R8 & 100 & 8.15 & 28.0 & 2.01 & 0.944 & 0.073 \\
  \end{tabular}
  \end{ruledtabular}
\end{table}

The grid and the methods are those of Sec.~\ref{sec:three} at $h_0 =
24$, with one box of grids about each puncture. N10R8 starts with
about $10800$ grids, N25R8 with $27600$, N50R8 with $59900$, and
N100R8 with $127000$. The one change is the gauge. The damping
parameter $\eta$ of the gamma driver has units of inverse mass, and
one constant cannot suit black holes of mass $\bar m$, their merger
products, and a far zone of mass $\Madm$. With constant $\eta$ the
heavy products grow in coordinates faster than their mass. We
therefore use a damping $\eta(x)$ that is computed from the conformal
factor~\cite{MueBru09}, with a floor of $1/(N m_{\rm b})$, the inverse
of the sum of the bare masses. It is a pointwise function of the
state and needs neither the positions of the punctures nor a rule for
mergers.

\subsection{Evolutions of black hole clusters}
\label{sec:collapse}

\begin{figure*}[p]
  \centering
  \includegraphics[width=\textwidth]{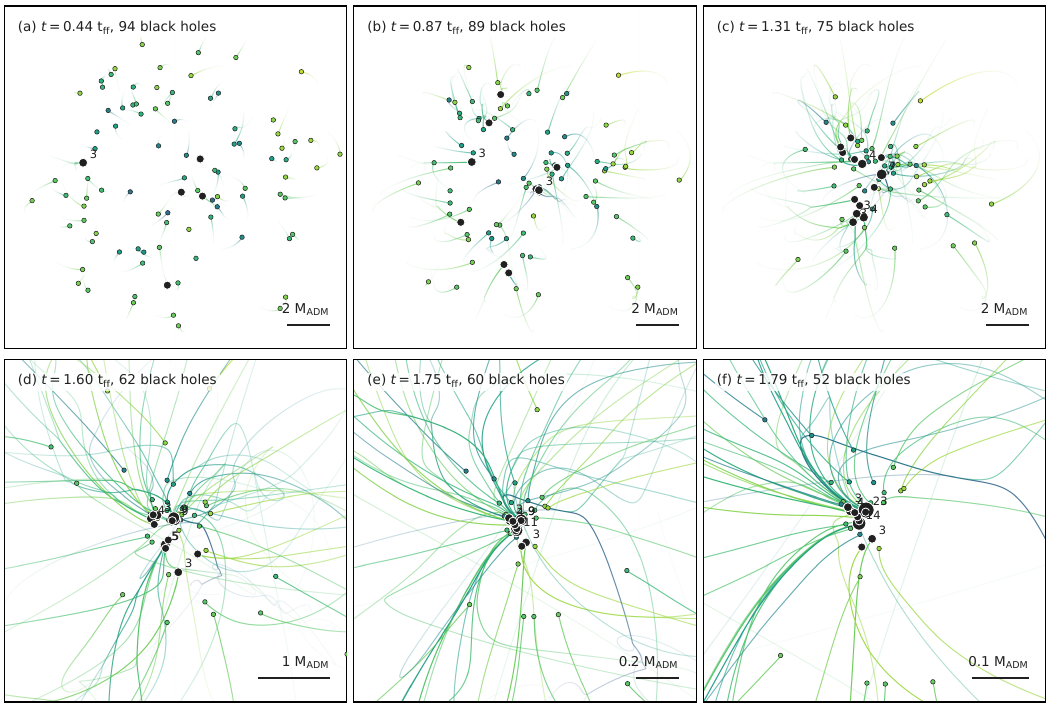}
  \caption{Collapse of the cluster of 100 black holes (N100R8), shown
    as in Fig.~\ref{fig:snap3}. Panels (b) to (e) are at the
    times of the four rows of that figure. The top row is at the scale
    of the cluster, the bottom row zooms in on the center in three
    steps. Panel (f) is just before one horizon forms about 93 of
    the black holes.}
  \label{fig:snap100}

  \vspace{0.5em}

  \includegraphics[width=\textwidth]{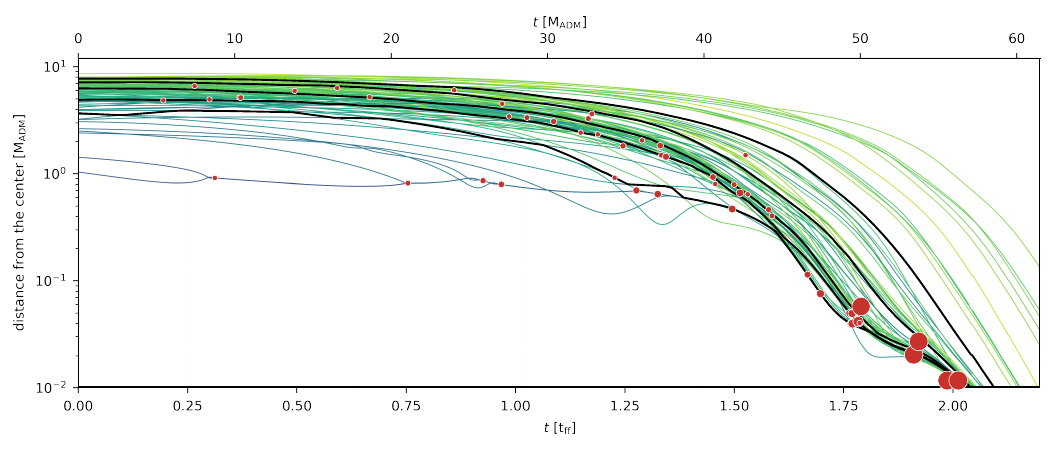}
  \caption{Distance of each of the 100 punctures of N100R8 from their
    mean position against time. The colors are those of
    Fig.~\ref{fig:snap100}. Black lines are the radii that contain 10,
    25, 50, 75, and 90 percent of the punctures. Red dots mark the
    mergers, with a size that grows with the number of black holes in
    the product. The punctures are followed also after their merger,
    when they are inside the horizon of the product.}
  \label{fig:dist100}
\end{figure*}

All four clusters with $R_0 = 8.15\,\Madm$ collapse to a single black
hole, without loss of a black hole and without failure of the
runs. Figure~\ref{fig:snap3} shows the three smaller clusters at four
times. The black holes move randomly given their initial momenta, but
soon fall toward the center. Those that start close to each other
merge on the way. In N10R8 the black holes merge in pairs and small
groups until the last two groups meet. In N50R8 only a minority of the
black holes has merged when one common horizon forms about 20 black
holes at once, which then contains 49 of the 50.
Recall that we do not run a horizon finder but use the puncture
spheres of Sec.~\ref{sec:code}, and also note that the punctures can
be tracked even inside an apparent horizon.

The largest run, N100R8 with 100 black holes, is shown in
Figs.~\ref{fig:snap100} and~\ref{fig:dist100}. During the first
free-fall time the cluster contracts slowly, and black holes merge in
pairs and a few triples. At $t = 1.3\,\tff$ there are still 75 black
holes, and the radius that contains half of the punctures has fallen
from $6.3$ to $2.2\,\Madm$. Then the collapse accelerates. This radius
is $0.14\,\Madm$ at $1.7\,\tff$ and $0.05\,\Madm$ at $1.79\,\tff$,
when one common horizon forms about 45 black holes at once, 34 of the
original black holes and 11 merger products. It contains 93 of the 100
black holes. The remaining seven follow in four further mergers, the
last at $t = 2.01\,\tff$. The run continues to $2.9\,\tff$ with a single black
hole to allow gravitational wave extraction at larger radii.

The collapse proceeds on the same time scale for all $N$
(Fig.~\ref{fig:count}). One horizon contains all black holes at $t_1 = 2.14$,
$2.19$, $1.78$, and $2.01\,\tff$ for $N = 10$, $25$, $50$, and $100$
(Table~\ref{tab:clu}). How the clusters get there changes with $N$,
from mergers in pairs and small groups for $N = 10$ to one common
horizon that takes in most of the cluster at once, at $1.75\,\tff$ for
$N = 50$ and at $1.79\,\tff$ for $N = 100$. The collapse becomes
collective as $N$ grows. Most mergers are direct collisions and not
inspirals, as in~\cite{BamShaRui25}.

The final black hole of N100R8 has a horizon mass of $M_H =
0.944\,\Madm$ and a dimensionless spin of $0.073$. The spin is the
angular momentum of the cluster. For the four runs, $J_{\rm
ADM}/M_H^2$ of the initial data agrees with the measured spin of the
final black hole within 7 percent.

\begin{figure*}[t]
  \centering
  \includegraphics[width=\textwidth]{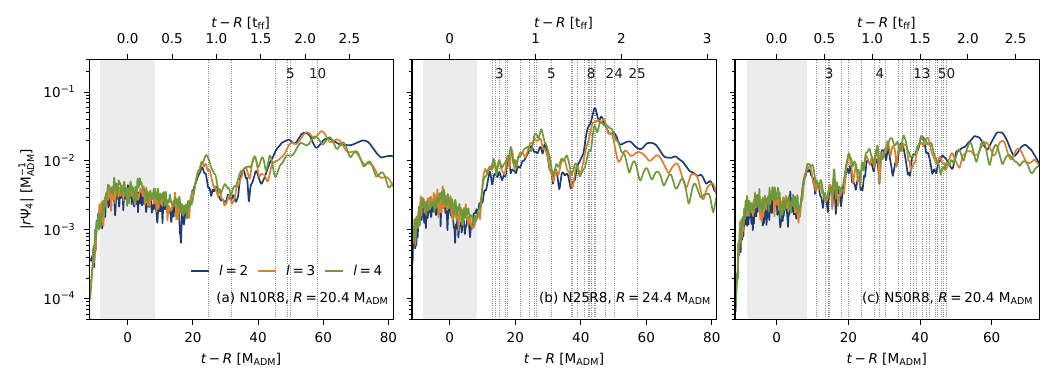}
  \caption{
    Gravitational waves of the clusters with 10 (a), 25 (b), and 50
    (c) black holes: $\Madm |\rPsi|$ summed over $m$ for $l = 2$, $3$,
    and $4$ at the extraction radius $R$ given in the panels, against
    retarded time $t - R$. Dotted lines mark the mergers, with the
    number of black holes in the larger products. The gray band covers
    the retarded times at which radiation that is emitted at $t = 0$
    within the cluster arrives. The upper axis gives the retarded time
    in units of the free-fall time.}
  \label{fig:cluwaves}

  \vspace{1.5em}

  \includegraphics[width=\textwidth]{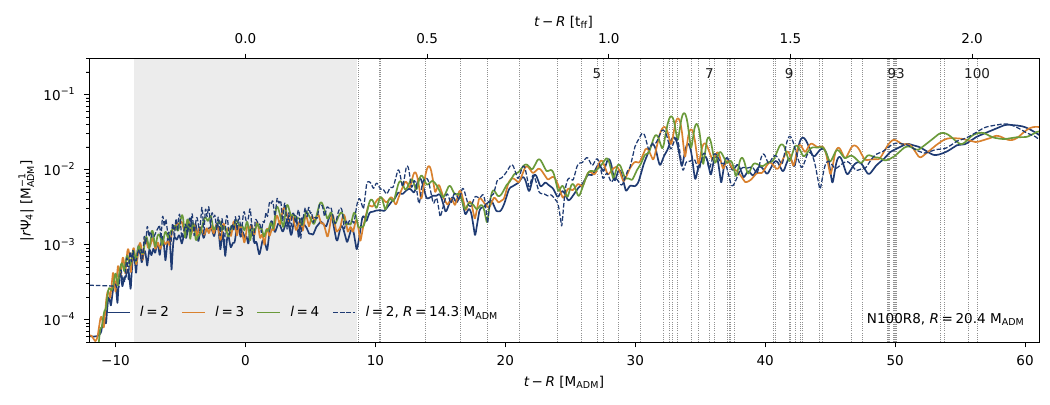}
  \caption{Gravitational waves of N100R8, shown as in
    Fig.~\ref{fig:cluwaves}, at the extraction radius $R =
    20.4\,\Madm$, and for $l = 2$ also at $14.3\,\Madm$ (dashed).}
  \label{fig:waves100}
\end{figure*}

\begin{figure*}[t]
  \begin{minipage}[t]{\columnwidth}
    \centering
    \includegraphics[width=0.91\columnwidth]{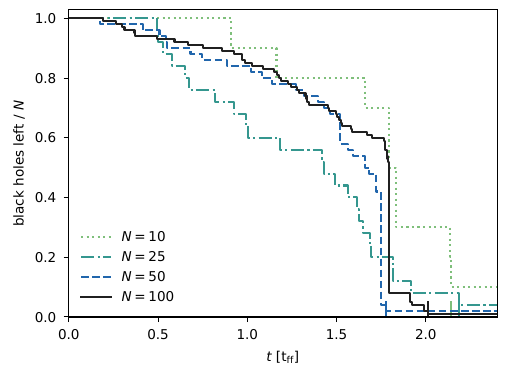}
    \caption{Number of black holes that are left, divided by $N$,
      against time in units of the free-fall time for the four
      clusters with $R_0 = 8.15\,\Madm$. The ticks at the lower edge
      mark the time from which one horizon contains all black holes.}
    \label{fig:count}
  \end{minipage}\hfill
  \begin{minipage}[t]{\columnwidth}
    \centering
    \includegraphics[width=0.91\columnwidth]{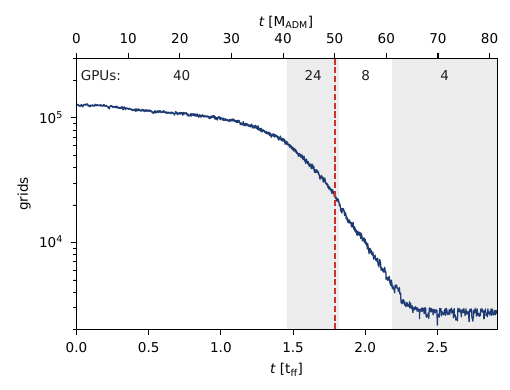}
    \caption{Number of grids of the run N100R8 against time. The
      bands are the stages of the run with their number of GPUs
      (H200). The dashed line marks the time when one horizon forms
      about 93 of the 100 black holes.}
    \label{fig:load}
  \end{minipage}
\end{figure*}

The gravitational waves of the four runs are shown in
Figs.~\ref{fig:cluwaves} and~\ref{fig:waves100}. In units of the mass
of the cluster the signals are of the same size for all $N$, with
$\Madm |\rPsi|$ between $10^{-3}$ and a few $10^{-2}$. The modes with
$l = 2$, $3$, and $4$ are equally strong, and the mergers appear as
bursts on a broad rise. The first part of each signal is radiation
that is already present in the initial data. For N100R8 the waves at
the two extraction radii agree in their level but not in detail, and
the signal has not decayed when the run ends at $t - R = 61\,\Madm$.
We therefore regard these waves as a demonstration that the wave
zone of such a run can be reached, and not as a complete waveform.

The ADM mass integral on spheres of finite radius $R$ drifts during
the runs.
We attribute it to a gauge effect of the near zone and not to radiation,
so that the radiated energy cannot be read off the mass at present. An
analysis of this drift is left for future work.

These runs are a demonstration of the method and have clear
limits. There is one set of initial data for each $N$, and we
have not attempted a convergence series for the clusters, in part
because already for $N=3$ and $4$ small differences can lead to very
different outcomes, see Sec.~\ref{sec:three}, but some global
features should exhibit convergence.
With the position-dependent damping of the shift the final black hole
drifts in the coordinates, for N100R8 at $0.16$ of the speed of light,
which is a gauge effect and not a kick.
Finally, while overall the method is successful and appears fundamentally
robust, we encountered one example of a more compact cluster that ended
with non-finite values, and the built-in checks of the code did not
point to a cause.
Other problems were addressed by the position-dependent shift damping,
$\eta(x)$, or for example traced back to irregularities in the server
interconnects.

\label{sec:wide}
It is straightforward to change the basic cluster setup considered so
far. We include four wider clusters in our first round of runs, see
Table~\ref{tab:clu}. The collapse takes longer in units of $\Madm$,
and the mergers are separated in time, so that they can be followed
one by one. In units of the free-fall time the outcome is the
same. For all eight runs one horizon contains all black holes between
$1.8$ and $2.3\,\tff$, although the free-fall time in units of
  $\Madm$ differs by a factor of four.

\label{sec:p100}

\section{Performance}\label{sec:perf}

The performance of \bam\ is work in progress. The runs of this paper
were done while the code was being developed, on one to sixteen
servers with four GPUs each, and we are only now moving to larger
configurations.
We report what the runs cost, and where the time goes when
more than one server is used.

\subsection{Cost of the runs}\label{sec:cost}

\begin{table}[b]
  \caption{Wall time and cost of selected runs. $N$ is the number of
    black holes. $T$ is the duration in the unit of the section of
    the run: the width of the seed function for the Brill wave
    (Sec.~\ref{sec:brill}), the total mass for R1
    (Sec.~\ref{sec:two}), the mass of two black holes for three and
    four black holes (Sec.~\ref{sec:three}), and the mean mass per
    black hole, $\bar m$, for the clusters (Sec.~\ref{sec:many}).
    The grid spacing at the black holes is $1/43$ of the mass of two
    black holes ($h_0 = 24$) except where $h_0$ is given, and except
    for the binary R1 ($M/51$, with $M$ the total mass). The Brill
    wave is the run of Sec.~\ref{sec:threshold} at the highest
    resolution, on A100 with 80\,GB. The other A100 have 40\,GB and
    the H200 141\,GB of memory.}
  \label{tab:cost}
  \begin{ruledtabular}
  \begin{tabular}{lrrrrr}
    Run & $N$ & $T$ & GPUs & hours & GPU-h \\
    \hline
    Brill wave, $n = 48$ & -- & 20 & 4 A100 & 2.0 & 8 \\
    R1, $i = 64$ & 2 & 300 & 12 A100 & 2.5 & 30 \\
    BSS-02 & 3 & 2200 & 12 A100 & 8.1 & 97 \\
    BSS-02, $h_0 = 20$ & 3 & 2200 & 16 A100 & 12.0 & 191 \\
    BSS-03, $h_0 = 16$ & 3 & 1230 & 28 A100 & 20.2 & 566 \\
    BBS-01 & 4 & 1354 & 4 H100 & 8.1 & 32 \\
    N10R20 & 10 & 3070 & 12 A100 & 7.8 & 94 \\
    N25R8 & 25 & 2650 & 32 A100 & 6.6 & 211 \\
    N50R8 & 50 & 4680 & 64 A100 & 17.4 & 1114 \\
    N100R8 & 100 & 8150 & 40 to 4 H200 & 33.4 & 1088 \\
  \end{tabular}
  \end{ruledtabular}
\end{table}

Table~\ref{tab:cost} lists wall time and cost of some of the runs of
Secs.~\ref{sec:brill} to~\ref{sec:many}. A Brill wave near the
threshold to $t = 20$ takes 25 minutes at $n = 32$ and 43 minutes at
$n = 40$ on four NVIDIA A100, and about two hours at $n = 48$, so that a
bisection of the threshold over ten amplitudes at the highest
resolution costs about 80 GPU-hours.
The binary to $T = 300\,M$ takes half an hour at $i = 32$ on one
server and $2.5$ hours at $i = 64$ on three servers
(Table~\ref{tab:r1}). On eight NVIDIA H200 the run at $i = 64$ to $T =
250\,M$ takes 53 minutes.  An encounter of three or four black holes
over one to two thousand $M$ takes several hours on one to three
servers at $h_0 = 24$. At $h_0 = 16$, BSS-03 takes 20 hours on seven
servers, 566 GPU-hours. The collapse of 50 black holes takes 17 hours
on 16 servers, about $1100$ GPU-hours.
The collapse of 100 black holes, followed to almost three free-fall
times, takes 33 hours and about $1100$ GPU-hours as well, on GPUs with
more memory and with a number of servers that follows the load, see
below.  These times include regridding, output and checkpoints.

The number of GPUs of a run is set by its memory, not by its speed.
We add servers to hold the grids, about one thousand grids of $16^3$
points per 40\,GB, and long runs are chains of jobs that continue from
checkpoints. Runs with many black holes become cheaper as they
proceed, since boxes are removed with every merger. The run N100R8
makes use of this (Fig.~\ref{fig:load}). It starts with $127000$ grids
on ten servers with four H200 each. When one horizon contains most of
the black holes, the number of grids has fallen by a factor of five,
and at the end $2800$ grids are left. The run was done in six stages,
each started from the last checkpoint of the one before, on ten
servers up to $t = 1.46\,\tff$, then on six, two, and finally one. The
cost per unit of time falls by a factor of 100 from the first stage to
the last.

Since the checkpoint implementation avoids dependence on
the number of GPUs and MPI ranks, a stage can continue on any number
of servers that holds the grids. This will also serve the inverse
situation well, when the number of grids grows with time, for example
in a simulation of critical collapse.

\subsection{One GPU and several servers}\label{sec:onegpu}

To give one number for orientation: for a single level with 45\,GB of
data, ten time steps take $1383$\,s on one CPU core and $7.3$\,s on
one H200. More informative is the comparison between GPUs. On one
level the H200 is faster than the A100 by a factor of $2.3$ to $2.7$,
which is the ratio of the memory bandwidths of the two GPUs and not
that of their floating point speed. A finite difference code of this kind
is bound by memory bandwidth. Every stage reads and writes all of its
data at least once, for stencils typically more often, so the
arithmetic intensity tends to be low.  With refinement the advantage
of the faster GPU shrinks, since the exchange between grids and levels
consists of many small, scattered operations. In production, with
twelve levels, one time step takes $0.26$\,ms per grid of $16^3$
points on an A100 and $0.12$\,ms on an H200.

\label{sec:scaling}

\begin{table}[b]
  \caption{Bandwidth for the transfer of data in GB/s, measured with
    CUDA-aware MPI between pairs of GPUs: a copy within the memory of
    one GPU, between two GPUs of one server, and between GPUs of two
    servers. All systems have four GPUs per server.}
  \label{tab:bandwidth}
  \begin{ruledtabular}
  \begin{tabular}{lrrr}
    GPU (system) & one GPU & one server & two servers \\
    \hline
    A100, 40\,GB (Grete) & 686 & 93.6 & 20.2 \\
    A100, 80\,GB (Lise) & 868 & 93.7 & 13.4 \\
    H200, 141\,GB (Lise) & 2080 & 132.8 & 47.7 \\
  \end{tabular}
  \end{ruledtabular}
\end{table}

The challenge of running on many GPUs is not floating point
performance. It is the transfer of data, and the available hardware
offers it in three layers of very different speed
(Table~\ref{tab:bandwidth}). Within the memory of a GPU data are copied
at about $700$ to $2000$\,GB/s, counting one read and one write
operation per value. Hardware specifications quote the rate of a
single memory operation, which is about twice as large, for example
$4.8$\,TB/s for the H200.
Between the four GPUs of a server the rate is lower by a factor of
seven to sixteen, and between servers again by a factor of three to
seven. A GPU that updates its grids at the rate of its memory
therefore waits for buffer points from other servers, although these
are a small fraction of the data. This is the reason for the design
choices of Sec.~\ref{sec:code} that reduce the number and the size of
the exchanges: one pass for all levels, fine buffers from one parent,
and shells instead of whole grids.

Since the number of GPUs is set by the memory, the relevant measure
is weak scaling with full GPUs. We quote the present optimum, obtained
on the H200 with the fastest network of the three systems. For a
single level of grids with $16^3$ points the efficiency per grid point
is $1.00$ on the one to four GPUs of one server and falls to $0.82$ on
32 GPUs. With twelve levels and grids of $30^3$ points it falls from
$1.00$ on four GPUs to $0.63$ on 32. Within a server nothing is lost.
On the system with the slowest network the same two numbers are $0.57$
and $0.42$, which shows directly what limits the scaling. For the runs
with ten and more black holes, regridding adds to this
(Sec.~\ref{sec:code}). Optimizations for these large runs are in
progress.

\section{Conclusions}\label{sec:conclusions}

We have presented \bam, a new code for numerical relativity on GPUs,
and its first applications to 3d vacuum spacetimes. The code
takes the moving puncture method and the fourth-order finite
differences of \BAM\ and places them on an octree of identical grids.
Three choices shape its numerical properties and its performance: the
exchange between refinement levels in one pass for all levels, with
the buffer points of a grid computed from its parent alone, time
steps per level with dense output of the Runge-Kutta scheme, and a
fourth-order multigrid solver for puncture data that uses the levels
of the octree directly. In many settings the results are reproducible
bit by bit for different numbers of GPUs, which we have used
throughout as a test.

For the collapse of gravitational waves we have evolved Brill data in
three dimensions without symmetry assumptions. Weak and strong waves
agree with published results of \BAM\ and \bamps. Near the threshold
of collapse, the bracket of~\cite{HilWeyBru17} is reproduced at three
resolutions, and the threshold of the finite difference runs is
located to $2.5 \times 10^{-4}$ in the amplitude, between $A =
4.69475$ and $4.695$ at the highest resolution. This is $0.002$, or
four parts in $10^4$, below the critical amplitude $A_* = 4.6967$ of
the axisymmetric spectral computations, and it approaches $A_*$ with
resolution. Such a run takes one
to two hours on four GPUs. Closer to the threshold the resolution on
the axis and the gauge limit the present runs.
The motivation for such runs lies beyond axisymmetry. Recent
simulations indicate that the axisymmetric threshold solutions without
twist are unstable to perturbations with
twist~\cite{Pre26}. Furthermore, since gravitational waves do not
carry angular momentum in axisymmetry, a 3-dimensional critical
collapse study can be used to explore the threshold of rotating black
holes in vacuum, where extremality is conjectured to take
place~\cite{KehUng24}.

For black holes, the calibration binary of~\cite{BruGonHan06} is
reproduced at five resolutions. At $i = 64$ the run to $T = 250\,M$
takes 53 minutes on eight GPUs, and time steps per level make it
faster by a factor of $2.5$ without a visible change of the result.
For three and four black holes we have repeated encounters
of~\cite{HeiBruDie25} over up to $2200\,M$. For weak scattering the
two codes agree in detail up to the closest approach. A strong
encounter of a binary with a single black hole ends in two mergers
that are well separated in time and in the gravitational wave signal.
As in~\cite{HeiBruDie25}, the outcome of strong encounters for $N=3$
and $4$ depends on the resolution, and is influenced by the inherent
sensitivity of $N$-body systems to even small changes in the initial
conditions.  The algorithm and its implementation in
\bam\ nevertheless handle $N>2$ quite robustly.
Finally, clusters of $N=10$, 25, 50, and 100 black holes at half the
virial velocities collapse to a single black hole within about two
free-fall times, by pairwise mergers for small $N$ and through one
common horizon for $N = 50$ and $100$. The run with 100 black holes
takes 33 hours and about $1100$ GPU-hours, on 40 GPUs at the start and
on four at the end.

Several immediate issues deserve further study.
The drift of the final black hole in the cluster mergers appears to be
a gauge effect, presumably linked to the shift condition and its outer
boundary condition.
Strong encounters would benefit from higher resolution for
convergence studies, but only within the limits inherent in $N$-body dynamics.
On the technical side, the efficiency on several servers is limited by
the bandwidth between them, and regridding takes a noticeable part of
the time for many black holes.

While it is open how far the specific combination of techniques in
\bam\ can be pushed for $N$ black holes, the method appears to be
fundamentally sound. For example, $N = 1000$ should be within easy
reach for the next level of hardware.
However, the goal is not to put more black holes into denser clusters,
but rather to investigate astrophysically more realistic clusters,
which need larger computational domains and longer simulation times.

Let us sort possible extensions of \bam\ by the effort that we
expect. Simple, since the infrastructure is in place, are finite
differences of sixth order~\cite{HusGonHan07}, which only need wider
buffers. \BAM\ generates stencils of order two to ten automatically
with Mathematica, including shifted stencils. We have not pushed
higher orders here, since spectral elements replace some aspects of
higher-order finite differences, with the exception of sixth or eighth
order for punctures on FD grids. Less simple, but straightforward in
principle based on experience with \BAM\ and \bamps, are the Cartoon
method for axisymmetric problems, cubed spheres for the far zone, and
the extension to the Z4 and generalized harmonic formulations.

Complex and multifaceted is the combination of spectral elements with
finite differences, but this is precisely one of the mid-term goals of
\bam\ as a GPU backend for \BAM\ {\it and} \bamps. In fact,
\bam\ already contains the spectral element method of \bamps\ on the
same octree, for scalar waves, and we expect that the combination of
both methods in one code will be useful well beyond black holes.

\section*{Data Availability Statement}

Some of the data that support the findings of this article are openly
available~\cite{BruGieHei26}: the data shown in the figures. The
simulation output and the \bam\ code are not publicly available at
this time. They are available from the authors upon reasonable
request.

\section*{AI Use Disclosure}

Claude Opus 5.5 and Claude Fable 5.2 were used to assist in writing C/C++
code, for Python scripts to run the code on compute clusters, to
collect data, to suggest ways to plot data, and to assist in writing
the manuscript.
Mathematica 15 (without AI tools) was used to derive
equations and to output algebra-heavy routines as C/C++ code.
The authors specified the algorithms, independently verified all
numerical results and plots, and take full responsibility for the
manuscript.

\begin{acknowledgments}
This work was partially supported by FCT (Portugal) through grant
numbers UID/00099/2025 and 2023.12549.PEX.
DC acknowledges support from the Isaac Newton Trust and the Leverhulme Trust Early Career Fellowship ECF-2025-424.
FMH has been supported by the Deutsche Forschungsgemeinschaft (DFG)
under Grant No.\@ 406116891 within the Research Training Group RTG
2522/1.
IM and TD acknowledge support from the DFG
under the project 504148597 (DI 2553/7).
AN and TD gratefully acknowledge support by the Leibniz ScienceCampus
SCALES (project W111/2025).
TD and HG acknowledge funding from the European Union (ERC, SMArt, 101076369).
HRR acknowledges financial support provided under the
European Union’s H2020 ERC Advanced Grant ``Black holes: gravitational
engines of discovery'' grant agreement no.\@ Gravitas-101052587.
Views and opinions expressed are however those of the authors only and
do not necessarily reflect those of the European Union or the European
Research Council. Neither the European Union nor the granting
authority can be held responsible for them.
The authors gratefully acknowledge the computing time made available
to them on the high-performance computers Grete at GWDG at the NHR
Center NHR@G\"ottingen and Lise at the NHR Center NHR@ZIB, and
specifically support by M. L\"auter. These Centers are jointly
supported by the Federal Ministry of Education and Research and the
state governments participating in the NHR
(\url{https://go-nhr.de/our-partners}).

\end{acknowledgments}

\bibliography{bamrefs}

\end{document}